\documentclass[a4paper,11pt]{article}

\usepackage[top=13mm, bottom=13mm, left=13mm, right=13mm, footskip=7mm]{geometry} 
\usepackage[T1]{fontenc}
\usepackage{lmodern}       
\usepackage{microtype}     
\usepackage{indentfirst}   
\usepackage{lineno}

\usepackage[none]{hyphenat}
\usepackage{placeins}      

\newcommand{\floatdividerrule}{{\color{black!20}\hrule height 0.4pt}}
\makeatletter
\def\@comflelt#1{%
  \ifdim\ht\@tempboxa>0pt
    \setbox\@tempboxa\vbox{%
      \unvbox\@tempboxa
      \vskip-0.5\floatsep\vskip-0.2pt
      \floatdividerrule
      \vskip 0.5\floatsep\vskip-0.2pt
      \box#1\vskip\floatsep
    }%
  \else
    \setbox\@tempboxa\vbox{\unvbox\@tempboxa\box#1\vskip\floatsep}%
  \fi
}
\def\@wtryfc#1{%
  \ifdim\ht\@outputbox>0pt
    \global\setbox\@outputbox\vbox{%
      \unvbox\@outputbox
      \vskip 6pt plus 1fil
      \floatdividerrule
      \vskip 6pt plus 1fil
      \box#1
    }%
  \else
    \global\setbox\@outputbox\vbox{\unvbox\@outputbox\vskip\@fpsep\box#1}%
  \fi
}
\makeatother

\usepackage{amsmath,amssymb} 
\usepackage{enumitem}        
\newcommand{\nomunit}[1]{\nobreak\hfill\mbox{\normalfont\footnotesize\sffamily\color{black!60}[#1]}} 

\usepackage{authblk}       

\renewcommand{\footnoterule}{%
  \kern -3pt
  \moveright\leftmargini\vbox{\hrule width \dimexpr\textwidth-2\leftmargini\relax height 0.4pt}%
  \kern 2.6pt
}
\makeatletter
\AddToHook{cmd/@maketitle/after}{%
  \long\def\@makefntext#1{%
    \noindent\hspace*{\leftmargini}%
    \parbox[t]{\dimexpr\textwidth-2\leftmargini\relax}{%
      \small\noindent\@textsuperscript{\normalfont\@thefnmark}#1%
    }%
  }%
}
\makeatother

\usepackage{xcolor}        

\definecolor{VividBlue}{RGB}{0,102,204}
\definecolor{AcademicNavy}{RGB}{0,50,95}

\definecolor{ThemeNavy}{RGB}{0,47,95}
\definecolor{ThemeIceBlue}{RGB}{247,251,255}
\definecolor{ThemeGreen}{HTML}{74B843}

\usepackage{graphicx}      
\graphicspath{{./}{appendix/}} 
\usepackage{tikz}
\usetikzlibrary{arrows.meta,backgrounds,calc,positioning}

\tikzset{
    every node/.append style={
        execute at begin node={
            \hyphenpenalty=10000\relax
            \exhyphenpenalty=10000\relax
        }
    }
}

\newcommand{\thesisdesc}{\sffamily\scriptsize}

\tikzset{
    thesis_font_main/.style = {font=\sffamily\small},
    thesis_font_sub/.style  = {font=\sffamily\footnotesize},
    thesis_font_desc/.style = {font=\sffamily\scriptsize},
    thesis_arrow/.style = {
        -{Stealth[length=5pt, width=4pt]},
        line width=1.0pt,
        draw=ThemeNavy
    },
    thesis_container/.style = {
        rectangle,
        rounded corners=4pt,
        line width=1.0pt,
        draw=ThemeNavy,
        fill=ThemeIceBlue!40,
        inner sep=7pt,
        thesis_font_main,
        align=center
    },
    thesis_procbox/.style = {
        rectangle,
        rounded corners=3pt,
        line width=0.9pt,
        draw=black!75,
        fill=gray!12,
        inner sep=6pt,
        thesis_font_main,
        align=center
    }
}

\usepackage{caption}       
\usepackage{array,tabularx,booktabs,makecell,ragged2e,rotating}
\newcommand{\lighttablerule}{%
  \noalign{\vskip 2pt{\color{black!25}\hrule height 0.3pt}\vskip 2pt}%
}

\usepackage{cite}          

\let\OLDthebibliography\thebibliography
\renewcommand\thebibliography[1]{
  \OLDthebibliography{#1}
  \setlength{\parskip}{0pt} 
  \setlength{\itemsep}{0pt plus 0.3ex} 
}

\usepackage{xurl}          
\usepackage{hyperref}      
\usepackage{bookmark}      
\usepackage{orcidlink}     

\hypersetup{
  colorlinks=true,
  linkcolor=VividBlue,
  urlcolor=VividBlue,
  citecolor=AcademicNavy
}

\newcommand{\doilink}[1]{%
  \href{https://doi.org/#1}{doi:\nolinkurl{#1}}%
}

\newcommand{\zenodolink}[1]{%
  {\def\UrlBreaks{\do\/\do-\do.\do:}%
  \href{https://doi.org/10.5281/zenodo.#1}{%
    \nolinkurl{doi:10.5281/zenodo.#1}%
  }}%
}

\newcommand{\githublink}[1]{%
  {\def\UrlBreaks{\do\/\do-}%
  \href{https://github.com/#1}{%
    \nolinkurl{#1}%
  }}%
}

\DeclareRobustCommand{\MonthYear}{%
  \ifcase\month\or January\or February\or March\or April%
  \or May\or June\or July\or August\or September\or October%
  \or November\or December\fi~\number\year
}

\begin{document}
\pagenumbering{roman}

\title{\vspace*{-12.0mm}\fontsize{13}{16.5}\fontseries{b}\selectfont Fine-Grained Wind Turbine Reliability Analytics and a Quantitative FMEA Foundation \\ Enabled by Corroborating Semantically Structured Maintenance Records with SCADA Data\par}

\author[1]{Max Malyi\orcidlink{0000-0002-1503-9798}\thanks{Corresponding author: \url{Max.Malyi@ed.ac.uk}\hfill \MonthYear}}
\author[1]{Jonathan Shek\orcidlink{0000-0001-5734-2907}}
\author[1]{Alasdair McDonald\orcidlink{0000-0002-2238-3589}}
\author[2]{André Biscaya\orcidlink{0000-0002-8158-4284}}

\affil[1]{Institute for Energy Systems, School of Engineering, The University of Edinburgh, Edinburgh, UK}
\affil[2]{IAIDA, Lisbon, Portugal}

\date{}

\maketitle
\thispagestyle{empty}
\enlargethispage{-2.8mm}

\vspace{-24pt}

\begin{abstract}
\phantomsection
\label{sec:abstract}
\noindent Effective maintenance of ageing wind fleets requires knowing which failure modes drive operational unavailability rather than work-order volume alone. Yet reliability surveys typically aggregate by subsystem, whereas failure modes and effects analysis (FMEA) relies on subjective expert panels and ordinal risk priority numbers. Supervisory control and data acquisition (SCADA) telemetry records non-generation without naming faults, while computerised maintenance management system (CMMS) work orders mix free-text narratives with coarse codes and unverified durations. Across 280~onshore turbines at 31~farms (2,563.3~commissioned turbine-years, 2017 to 2026), this study integrates SCADA telemetry, alarm and status logs, and semantically structured CMMS work orders (from a governed language-model workflow) with registered hardware topologies. Separating administrative records from physical failures, the framework reconstructs non-generation episodes, applies mutually exclusive attribution, and de-duplicates shared episodes within each group. Of 10,447~eligible CMMS-recorded events, 28.2\% carry primary attributed downtime (6.294~h/turbine-year), whereas 61.2\% resolve without attribution (chiefly during low wind or operation) and 10.6\% remain unresolved. A physical-burden FMEA, normalised by topology-eligible exposure, decomposes annual attributed downtime into empirical occurrence and observed severity and omits unvalidated detectability scores. This decomposition separates recurrent blade-surface repairs, rare prolonged drivetrain and structural stoppages, and small-cohort generator faults, sharing only two top-ten priorities with event-rate rankings. Duration and matching sensitivity tests bound fleet attributed downtime to 5.798 to 6.701~h/turbine-year, keep the top three burden priorities fixed, and retain at least nine of the ten burden leaders in every scenario. Multi-track governance quarantines ambiguous and protective-trip profiles, which lifts the drivetrain above converter and pitch systems in system burden, while keeping unresolved cases and zero-downtime monitoring and safety defects visible. Although magnitudes are fleet-specific, this provenance-linked, tool-agnostic architecture grounds FMEA in physical unavailability across repairable industrial fleets.
\end{abstract}

\begingroup
\small
\begin{quotation}
\end{quotation}
\endgroup

\vspace{0.35em}
\noindent\hspace*{\leftmargini}%
\begin{minipage}{\dimexpr\textwidth-2\leftmargini\relax}
\hrule height 0.4pt
\vspace{0.75em}
\begingroup
\small
\phantomsection
\label{sec:nomenclature}
\noindent\textbf{Nomenclature}\par
\vspace{0.55em}

\begin{description}[leftmargin=2.0cm, labelwidth=1.75cm, labelsep=0.25cm, align=left, nosep, itemsep=1.5pt, font=\normalfont]
    \item[CMMS] Computerised maintenance management system
    \item[CMS] Condition monitoring system
    \item[FMEA] Failure modes and effects analysis
    \item[LLM] Large language model
    \item[RDS-PP] Reference Designation System for Power Plants
    \item[RPN] Risk priority number
    \item[SCADA] Supervisory control and data acquisition
    \item[WTG] Wind turbine generator
\end{description}

\vspace{0.45em}
{\color{black!20}\hrule height 0.4pt}
\vspace{0.45em}

\begin{description}[leftmargin=2.0cm, labelwidth=1.75cm, labelsep=0.25cm, align=left, nosep, itemsep=1.5pt, font=\normalfont]
    \item[$B_f^{\mathrm{obs}}$] Observed annual burden for failure mode $f$\nomunit{h/applicable turbine-year}
    \item[$C^{\mathrm{A}}$] Maintenance-event attribution coverage\nomunit{\%}
    \item[$E$] Compatible commissioned calendar exposure\nomunit{turbine-years}
    \item[$H^{\mathrm{A}}$] SCADA-observed attributed downtime, de-duplicated by episode\nomunit{h}
    \item[$H_{\mathrm{ann}}^{\mathrm{A}}$] Annual attributed downtime\nomunit{h/turbine-year}
    \item[$\lambda^{\mathrm{A}}$] Attributed maintenance-event rate\nomunit{events/turbine-year}
    \item[$\lambda^{\mathrm{M}}$] CMMS-recorded failure-related maintenance-event rate\nomunit{events/turbine-year}
    \item[$O_f^{\mathrm{M}}$] Empirical occurrence for failure mode $f$\nomunit{events/applicable turbine-year}
    \item[$S_f^{\mathrm{obs}}$] Observed operational severity for failure mode $f$\nomunit{h/eligible event}
\end{description}
\endgroup
\end{minipage}

\vfill
\clearpage
\pagenumbering{arabic}


\section{Introduction}
\label{sec:introduction}

\subsection{Background}
\label{subsec:background}

Operation and maintenance (O\&M) accounts for 12\% to 30\% of onshore and roughly 32\% of offshore wind-energy lifecycle expenditure~\cite{pfaffel_performance_2017,dao_wind_2019,fox_review_2022,izquierdo_importance_2020}. As substantial capacity approaches or exceeds a nominal 20-year design life~\cite{ziegler_lifetime_2018,pakenham_review_2021}, asset managers must prioritise inspections, spare parts, and continued operation across fleets differing in design, loading, and maintenance practice. Reliable planning therefore requires retrospective field evidence that separates frequent minor tasks from prolonged availability losses without mistaking fleet heterogeneity for uniform wear-out.

Empirical wind-turbine surveys establish baselines across thousands of turbine-years~\cite{carroll_failure_2016,pfaffel_performance_2017,dao_wind_2019,artigao_failure_2021,walgern_reliability_2026}. Their reported rates and downtime nevertheless vary widely because event criteria, duration floors, and exposure denominators differ~\cite{alhmoud_review_2018,hahn_recommended_2017,iec_wind_availability_2019,leahy_issues_2019}. Multi-source studies, including ReliaWind~\cite{gayo_final_2011,wilkinson_european_2010} and integrated supervisory control and data acquisition (SCADA), alarm, and maintenance analyses~\cite{leahy_automatically_2017}, show that no single archive forms a complete failure register. Ten-minute SCADA telemetry tracks operating state without naming physical faults, and alarm and status logs generate cascading or mischaracterised activations that require multi-stream operational corroboration to separate artefacts and symptomatic trips from underlying physical faults~\cite{qiu_wind_2012,wei_wind_2021,morshedizadeh_case_2023}. Computerised maintenance management system (CMMS) work orders suffer from missing fields, inconsistent coding, and uneven use of the Reference Designation System for Power Plants (RDS-PP), a hierarchical equipment-coding standard~\cite{VGB_RDSPP_Part32_2021,hodkiewicz_cleaning_2016,leahy_issues_2019,walgern_impact_2024}. Component-resolved pitch and converter surveys~\cite{walgern_reliability_2023,anderson_trends_2025} further show that subsystem totals mask opposing component behaviour across turbine topologies (hardware and power-conversion configurations).

Failure modes and effects analysis (FMEA) and failure modes, effects and criticality analysis address this diagnostic gap by structuring failure modes, mechanisms, causes, effects, and controls~\cite{iec_fmea_2018,scheu_systematic_2019}. Conventional wind-turbine implementations, however, rely on expert taxonomies and ordinal risk priority numbers (RPNs), which multiply ranked severity, occurrence, and detectability ratings. As noted by the International Electrotechnical Commission (IEC) in IEC~60812~\cite{iec_fmea_2018}, ordinal RPNs introduce step-change gaps, non-equivalent product ties (distinct rating triples sharing one score), and implicit equal weighting~\cite{huang_failure_2020,tazi_using_2017,li_failure_2021}. Fuzzy, multi-criteria, and dependency extensions refine rating aggregation~\cite{dinmohammadi_fuzzy-fmea_2013,li_failure_2021,wang_integrated_2022}, whereas cost- and downtime-based formulations introduce physical or economic units~\cite{iec_fmea_2018,tazi_using_2017,ozturk_failure_2018}. Most of these variants still depend on expert scoring or subsystem-level data, and recent fully data-driven multi-criteria FMEA frameworks built on structured industrial failure records still yield dimensionless composite rankings rather than physically dimensioned unavailability burdens reconciled from noisy multi-OEM archives~\cite{ervural_fully_2023}. Wind-turbine asset management therefore faces a persistent divide between coarse but objective operational statistics and granular but subjective mode-level FMEA.

Closing that divide requires extracting component, action, and failure-mode structure from free-text CMMS narratives. Supervised text-mining classifiers remain constrained by scarce training labels, rare classes, and annotator disagreement~\cite{salo_work_2019,lutz_digitalization_2022,lutz_kpi_2023,walgern_impact_2024}. In preceding work within this research programme, a large language model (LLM) workflow combining schema-constrained, topology-aware taxonomy discovery and record labelling produced reviewed failure-mode profiles traceable to source work orders across heterogeneous wind turbine generator (WTG) archives~\cite{malyi_wind_2026}. Semantic structuring alone, however, yields only maintenance-record counts. Defensible reliability rates and empirical FMEA also require episode linkage, downtime attribution, exposure normalisation, and evidence-status governance.

\subsection{Problem statement}
\label{subsec:problem_statement}

Three methodological deficits impede the conversion of operational archives into failure-mode reliability metrics and empirical FMEA inputs:

\begin{enumerate}[nosep]
    \item \textbf{Diagnostic loss under subsystem aggregation:} Broad subsystem headings pool disparate component faults, maintenance actions, and outage durations~\cite{walgern_reliability_2023,anderson_trends_2025}. They also conflate administrative work-order counts with turbine unavailability.

    \item \textbf{Unresolved multi-source linkage and exposure:} Linking CMMS work orders to SCADA telemetry and alarm and status logs is complicated by hour-boundary timestamp heaping (rounding logged times to the hour), work-order multiplicity (several orders per stoppage), low-wind or grid curtailment (externally instructed output caps), censoring (stoppages crossing archive boundaries), and inconsistent exposure denominators that dilute rates across non-applicable turbines or omit zero-event units~\cite{leahy_issues_2019,pelka_fielddatabased_2023}. Unattributed and unresolved records should be neither dropped nor treated as zero downtime. Preventing both outcomes requires outcome-resolved accounting with explicit precedence, within-stratum episode de-duplication (counting shared stoppages once per analytical group), and source provenance.

    \item \textbf{Subjective FMEA scoring and unmeasured detectability:} Field-grounded FMEA requires physical consequence units, together with governance for ambiguous, non-stoppage, and unresolved profiles. Where archives lack full preventive records, condition monitoring system (CMS) sensor histories, and validated precursor lead times, inferring detectability ($D$) from maintenance-type shares introduces an uncalibrated preference rather than measured detection capability~\cite{ozturk_failure_2018,scheu_systematic_2019}.
\end{enumerate}

\subsection{Research objectives and scope}
\label{subsec:research_objectives}

To address these deficits, this study investigates how provenance-linked, semantically structured CMMS work orders can be integrated with curated SCADA telemetry, alarm and status logs, and registered asset topologies. The integration aims to deliver outcome-resolved wind-turbine reliability measures and an auditable physical-burden foundation for operational FMEA. Four objectives structure the study of 280~onshore WTGs (31~farms, 12~models, five original equipment manufacturers (OEMs); 2,563.3~commissioned turbine-years):

\begin{enumerate}[nosep]
    \item Reconstruct non-generation episodes from SCADA telemetry and alarm and status logs, and link eligible CMMS work orders to them under mutually exclusive attribution rules. The operational streams corroborate operating state, outage bounds, and cross-stream non-contradiction rather than physical fault causation.

    \item Quantify outcome-resolved event rates, associated-episode rates, attribution coverage, and de-duplicated annual attributed downtime across systems, actions, and failure modes under compatible fleet and topology-eligible exposures.

    \item Replace ordinal RPNs with a decomposed physical unavailability burden and multi-track governance that omits unvalidated detectability while keeping quarantined, unresolved, alarm-only, and non-stoppage defects visible.

    \item Evaluate sensitivity to episode-duration thresholds, matching tolerances, and exposure scope, and translate provenance-linked findings into operator review workflows and CMMS recording improvements.
\end{enumerate}

The authors' preceding study~\cite{malyi_wind_2026} details the upstream LLM taxonomy discovery, record labelling, an 800-record single-author assessment, and profile-suitability review, extending their earlier fixed-label benchmarking and exploratory synthesis~\cite{malyi_comparative_2026,malyi_exploratory_2026}. That upstream work stops at descriptive record counts. The present study scales the authors' single-farm corroboration pilot~\cite{malyi_reliability_2025} to 31~farms and makes two complementary contributions: fleet-wide outcome-resolved reliability accounting and empirical physical-burden FMEA.

Two scope boundaries apply. First, the analysis stops at SCADA-observed attributed hours per turbine-year. Across 12~models rated from 0.66 to 3.2~MW, this measure provides a physical baseline that is independent of power-curve (wind-speed-to-output) and market assumptions; generation counterfactuals (estimated MWh lost) and O\&M cost integration are left to future work. Second, turbine age (predominantly 17 to 22~years) co-varies with model and technology generation, so the analysis addresses retrospective reliability accounting and FMEA rather than wear-out or life-extension inference.

Sections~\ref{sec:data_preprocessing} and~\ref{sec:methodology} detail the archives and accounting framework, Section~\ref{sec:results} reports the empirical findings and sensitivity audits, Section~\ref{sec:discussion} examines governance and validity limits, and Section~\ref{sec:conclusions} concludes.

\section{Operational data and pre-processing}
\label{sec:data_preprocessing}

\subsection{Fleet portfolio and registered topologies}
\label{subsec:portfolio_topologies}

The monitored onshore fleet comprises 280~WTGs across 31~wind farms (12~models, 5 OEMs; 635.2~MW total). Turbines are rated from 0.66 to 3.2~MW (predominantly 2.0 to 3.0~MW) and were aged 9 to 27~years in 2026 (chiefly 17 to 22~years, co-varying with model and technology generation). Complete asset registers, including zero-event turbines, define the hardware populations used for conditional exposure (Subsection~\ref{subsec:exposure_burden}). The registers record 273~geared and 7~direct-drive drivetrains. Across standard speed- and power-conversion classes, they list 206~Type~III partial-converter doubly-fed induction generators (DFIGs), 45~Type~II variable-slip wound-rotor induction generators, 22~Type~I fixed-speed squirrel-cage induction generators (SCIGs), and 7~Type~IV full-converter direct-drive electrically excited synchronous generators. Pitch control uses 150~hydraulic and 130~electrical systems, and yaw braking uses 128~friction, 115~hydraulic, and 37~electromechanical brakes.

\subsection{Multi-source operational archives and curation}
\label{subsec:archives_curation}

SCADA telemetry, alarm and status logs, and CMMS work orders are aligned over $[1~\text{January 2017},\allowbreak\ 1~\text{March 2026})$ UTC through canonical turbine identifiers and timestamps, without forcing a uniform temporal resolution (Table~\ref{tab:portfolio_data_handover}, Panel~A). Across the 280~turbines, the study window yields 2,563.3~commissioned turbine-years (Subsection~\ref{subsec:exposure_burden}). SCADA and CMMS coverage starts in 2017, whereas multi-farm alarm and status logs begin on 1~January 2021; absent pre-2021 alarms therefore reflect archive availability rather than fault-free operation.

Curated 10-minute SCADA telemetry spans 134.8~million half-open $[t - 10~\mathrm{min}, t)$ intervals across active power, generator speed, rotor speed, and nacelle wind speed signals. Rule-based checks invalidate anomalies without interpolating gaps. They remove joint signal freezes, defined as runs of at least six consecutive intervals (1~h) in which all applicable non-missing signals remain unchanged. Shorter plateaux of three to five intervals are flagged as warnings so that genuine 30-minute standstills are preserved. Missing or invalidated SCADA measurements never count as downtime. Time-weighted restoration from 15-second SCADA telemetry (available from 2022) recovers 46,656~natively missing cells across 16,620~rows without overwriting freezes, yielding 96.50\% full-signal completeness. Structurally inapplicable speed signals (such as generator speed on direct-drive units) are flagged separately. Usable SCADA measurements then define three state variables: \texttt{Power\_State} (5~kW deadband separating net generation from parasitic draw or idling), \texttt{Motion\_Evidence} (model-specific stationary speed deadbands), and \texttt{Wind\_Regime} (model cut-in and cut-out operating wind thresholds).

The alarm-and-status archive comprises 7.24~million closed alarm and status records from 2021 to 2026, standardised across controller statuses, downtime tags, and 769~canonical \texttt{Alarm\_Report} labels. Conditionally populated diagnostic fields (\texttt{Reported\_System}, \texttt{Reported\_Component}, and \texttt{System\_on\_Maintenance}) are mapped to the modified RDS-PP taxonomy described below.

The CMMS work-order archive was retrieved under legacy \emph{Corrective} and \emph{Predictive} queries; other maintenance types are absent, and planning status is unverified. The archive holds 16,316~work orders: 15,009~WTG and 1,307~balance-of-plant (BoP; shared substation, switchgear, and site grid infrastructure). Relational consolidation merges narratives, work logs, and failure-code text into one record per work-order identifier (\texttt{WO\_ID}). The administrative UTC bounds (\texttt{Action\_Start}, \texttt{Action\_Finish}) often reflect retrospective closure and include valid zero-duration entries. They also show roughly 41\% hour-boundary heaping, against a 20.82-day median same-turbine inter-start gap. Because functional-location codes were fragmented, a two-tier modified RDS-PP taxonomy based on VGB-S-823 Part~32~\cite{VGB_RDSPP_Part32_2021} maps 123~legacy codes onto 99~Tier-1 system codes (63~WTG, 36~BoP) and 19~analytical WTG system groups. The mapping splits \emph{Rotor Blades} from \emph{Hub \& Main Shaft}, reallocates 23~legacy pitch subcodes to \texttt{MDA30}, and unifies cooling loops under \texttt{MUR20}.

\begin{table}[!htbp]
    \centering
    \footnotesize
    \setlength{\tabcolsep}{4.5pt}
    \renewcommand{\arraystretch}{1.14}
    \caption[Operational archives and upstream semantic handover summary]{Curated multi-source operational archives (Panel~A) and four-stage upstream semantic-structuring handover~\cite{malyi_wind_2026} to the eligible study cohort (Panel~B).}
    \label{tab:portfolio_data_handover}
    \begin{tabularx}{\linewidth}{@{} >{\RaggedRight\arraybackslash}p{3.0cm} >{\RaggedRight\arraybackslash}p{2.2cm} >{\RaggedRight\arraybackslash}p{3.0cm} >{\RaggedRight\arraybackslash}X @{}}
        \toprule
        \textbf{Stream or stage} & \textbf{Period / scope} & \textbf{Volume} & \textbf{Core curation, analytical role, and key boundary} \\
        \midrule
        \multicolumn{4}{@{}l@{}}{\underline{\strut\textit{Panel A: Curated multi-source operational archives (280~WTGs, 31~farms; 2,563.3~turbine-years)}}} \\
        \addlinespace[2pt]
        SCADA telemetry & 2017 to 2026 (UTC) & 134.8~million 10-min rows (96.50\% complete) & Half-open $[t - 10~\mathrm{min}, t)$ rows; $\ge 6$-row joint-freeze invalidation without interpolation; 15-s gap restoration from 2022; \texttt{Power\_State}, \texttt{Motion\_Evidence}, and \texttt{Wind\_Regime}. \\
        \lighttablerule
        Alarm and status logs & 2021 to 2026 (UTC) & 7.24~million closed rows (769~reports) & Standardised statuses, downtime fields, and RDS-PP-mapped equipment tags; unavailable before 1~January 2021. \\
        \lighttablerule
        CMMS work orders & 2017 to 2026 (UTC) & 16,316~orders (15,009~WTG; 1,307~BoP) & Consolidated by \texttt{WO\_ID}; two-tier modified RDS-PP (63~WTG codes, 19~WTG groups). Legacy \emph{Corrective}/\emph{Predictive} extract; unverified planning; $\approx 41\%$ hour heaping. \\
        \midrule
        \multicolumn{4}{@{}l@{}}{\underline{\strut\textit{Panel B: Upstream LLM semantic structuring and eligibility handover funnel~\cite{malyi_wind_2026}}}} \\
        \addlinespace[2pt]
        1. Curated archive entry & 2017 to 2026 & 16,316~work orders & De-identified narratives processed via zero-retention API (\texttt{gpt-5.4-thinking}) with topology-aware discovery and JSON-validated labelling. \\
        \lighttablerule
        2. Semantic acceptance & Full archive & 11,661~accepted (71.5\%) & 11,627~specific failure-mode labels plus 34~\texttt{Other} (\texttt{High} confidence, unflagged), versus 1,214~\texttt{Not Applicable} and 3,441~\texttt{Not enough information}. \\
        \lighttablerule
        3. Suitability review & In-scope WTG & 1,271~merged profiles (10,499~rows) & Contextual \emph{Retain}/\emph{Flag}/\emph{Exclude} review (deferring 1,162~BoP and \texttt{MISC}/\texttt{Other} rows, including 156~in-window WTG) plus eight merges (1,279 to 1,271): 1,047~retained (8,934~rows), 213~flagged (1,514), 11~excluded (51). \\
        \lighttablerule
        4. Eligible study cohort & 1~Jan 2017 to 1~Mar 2026 & 10,447~WTG events (1,260~contexts) & Drops 11~excluded profiles (51~rows) and 1~out-of-window retained row, leaving 8,933~retained events (1,047~contexts) and 1,514~flagged events (213~contexts). \\
        \bottomrule
    \end{tabularx}

    \vspace{2pt}
    \begin{minipage}{\linewidth}
        \footnotesize
        \textit{Note:} WTG: wind turbine generator; SCADA: supervisory control and data acquisition; RDS-PP: Reference Designation System for Power Plants; CMMS: computerised maintenance management system; BoP: balance of plant; LLM: large language model; API: application programming interface; \texttt{WO\_ID}: work-order identifier; \texttt{MISC}: miscellaneous.
    \end{minipage}
\end{table}

\subsection{Upstream LLM semantic structuring and profile-suitability handover}
\label{subsec:semantic_handover}

Upstream semantic structuring~\cite{malyi_wind_2026} processed all 16,316~curated CMMS work orders after operator-approved de-identification of commercial, operator, OEM, and site identifiers (no personal data were present). Processing used a zero-data-retention application programming interface (API), under which prompts and outputs are neither stored nor used for training. Topology-aware taxonomy discovery and isolated record labelling with \texttt{gpt-5.4-thinking}~\cite{openai_gpt54_2026} applied several safeguards: JSON-schema validation, automatic acceptance only at unflagged \texttt{High} confidence, deterministic exclusions (\emph{Preventive}, \emph{Retrofit}, and unresolved actions), escape categories (\texttt{Not enough information}, \texttt{Not Applicable}, \texttt{Other}), and \texttt{WO\_ID} provenance. LLM auditing also corrected pitch narratives misfiled under generic blade or hydraulic codes. It further resolved generic \emph{Repair} entries into component actions, shifting a legacy \emph{Repair}-to-\emph{Replacement} ratio above 10:1 to an accepted \emph{Replace}-to-\emph{Repair} ratio above 3:1. Accepted failure-mode labels (11,661~records, 71.5\%; Table~\ref{tab:portfolio_data_handover}, Panel~B) link to four-field descriptive profiles (failure-mode title, common mechanisms, possible symptoms, and candidate causes) that provide reviewable engineering context. Operational effects were withheld from LLM extraction so that unavailability could be measured empirically from SCADA telemetry and alarm and status logs (Section~\ref{sec:methodology}).

Two upstream audits bound semantic quality~\cite{malyi_wind_2026}. In a balanced 800-record single-author review, mean field approval reached 86.3\% (87.7\% on specific failure-mode titles, versus 46.7\% on unresolved and 67.8\% on inapplicable escapes). Because no multi-expert reference cohort exists, semantic validity (narrative support for a label) remains distinct from physical ground truth. A separate audit of all 101~\emph{Replace gearbox} work orders identified 48~provisional replacement groups, 34~duplicate or follow-up accounts, and 19~unconfirmed or administrative entries, quantifying work-order multiplicity.

A contextual suitability review, conducted blind to SCADA downtime, then classified in-scope WTG profiles as \emph{Retain} (explicit defect or functional loss), \emph{Flag} (unresolved indication, protective trip, or mixed preventive-and-defect wording), or \emph{Exclude} (routine or intervention-only work)~\cite{malyi_wind_2026}. Contextual BoP entries and entries in the out-of-scope miscellaneous system category (\texttt{MISC}) or \texttt{Other} were deferred. After eight conservative merges and study-window filtering (stagewise counts in Table~\ref{tab:portfolio_data_handover}, Panel~B), the handover delivers 10,447~eligible WTG events across 1,260~active contexts: 8,933~retained events (1,047~contexts) and 1,514~flagged events (213~contexts). Each context pairs a failure-mode profile with its Tier-1 RDS-PP system code and applicable hardware topology, which keeps rare defects unpooled across incompatible designs. The 1,260-context total therefore reflects partitioning across 63~WTG system codes and multiple turbine topologies rather than many distinct modes per system.

\section{Methodology}
\label{sec:methodology}

\subsection{Analytical framework and counting units}
\label{subsec:analytical_units}

\begin{figure}[!htbp]
    \centering
    \begin{tikzpicture}[
    x=1cm,
    y=1cm,
    bandbox/.style={
        rectangle,
        rounded corners=4pt,
        line width=0.6pt,
        draw=ThemeNavy!35,
        fill=ThemeIceBlue!25
    },
    bandlabel/.style={
        font=\sffamily\scriptsize\bfseries,
        text=ThemeNavy,
        rotate=90,
        align=center,
        inner sep=1pt
    },
    inputbox/.style={
        thesis_procbox,
        thesis_font_sub,
        minimum width=5.13cm,
        text width=4.80cm,
        minimum height=1.70cm,
        inner xsep=4pt,
        inner ysep=5pt
    },
    accountbox/.style={
        thesis_container,
        thesis_font_sub,
        minimum width=3.77cm,
        text width=3.45cm,
        minimum height=1.80cm,
        inner xsep=4pt,
        inner ysep=5pt
    },
    measuresbox/.style={
        thesis_container,
        thesis_font_sub,
        minimum width=12.19cm,
        text width=11.75cm,
        minimum height=1.80cm,
        inner xsep=5pt,
        inner ysep=5pt
    },
    fmeabox/.style={
        rectangle,
        rounded corners=3pt,
        line width=0.9pt,
        draw=ThemeNavy,
        fill=ThemeIceBlue!65,
        minimum width=5.13cm,
        text width=4.80cm,
        minimum height=2.55cm,
        inner xsep=4pt,
        inner ysep=5pt,
        thesis_font_sub,
        align=center
    },
    statusbox/.style={
        rectangle,
        rounded corners=3pt,
        line width=0.9pt,
        draw=ThemeGreen!85!black,
        fill=ThemeGreen!12,
        minimum width=5.13cm,
        text width=4.80cm,
        minimum height=2.55cm,
        inner xsep=4pt,
        inner ysep=5pt,
        thesis_font_sub,
        align=center
    },
    flaggedbox/.style={
        rectangle,
        rounded corners=3pt,
        line width=0.9pt,
        draw=orange!85!black,
        fill=orange!12,
        minimum width=5.13cm,
        text width=4.80cm,
        minimum height=2.55cm,
        inner xsep=4pt,
        inner ysep=5pt,
        thesis_font_sub,
        align=center
    }
]

    \node[inputbox] (handover) at (2.567, -0.85) {
        \textbf{Structured CMMS handover}\\[2pt]
        {\thesisdesc 10,447~eligible WTG events (8,933~retained; 1,514~flagged) with accepted system, action, and failure-mode labels}
    };
    \node[inputbox] (streams) at (8.200, -0.85) {
        \textbf{Curated operational streams}\\[2pt]
        {\thesisdesc 10-min SCADA telemetry (2017 to 2026) and alarm and status logs (2021 to 2026) for episode reconstruction}
    };
    \node[inputbox] (registers) at (13.833, -0.85) {
        \textbf{Asset and topology registers}\\[2pt]
        {\thesisdesc 280~WTGs across 31~farms (2,563.3~turbine-years); fleet and registered topology-eligible populations}
    };

    \node[accountbox] (maintenance) at (1.885, -3.95) {
        \textbf{Eligible events}\\[1pt]
        $N_k^{\mathrm{M}}$\\[1pt]
        {\thesisdesc Work-order multiplicity retained; routed via attribution logic}
    };
    \node[accountbox] (attributed) at (6.095, -3.95) {
        \textbf{Attributed events}\\[1pt]
        $N_k^{\mathrm{A}}$\\[1pt]
        {\thesisdesc Primary duration, censoring, conflict, and label rules met}
    };
    \node[accountbox] (episodes) at (10.305, -3.95) {
        \textbf{Unique episodes}\\[1pt]
        $M_k^{\mathrm{A}}$\\[1pt]
        {\thesisdesc Associated episodes de-duplicated within stratum $k$}
    };
    \node[accountbox] (duration) at (14.515, -3.95) {
        \textbf{Attributed downtime}\\[1pt]
        $H_k^{\mathrm{A}}$\\[1pt]
        {\thesisdesc SCADA hours summed once per episode (qualified alarm duration separate)}
    };

    \node[measuresbox] (measures) at (6.095, -6.75) {
        \textbf{Outcome-resolved reliability accounting}\\[3pt]
        {\thesisdesc
        Maintenance-event rates and attribution coverage: $\lambda_k^{\mathrm{M}}$, $\lambda_k^{\mathrm{A}}$, $C_k^{\mathrm{A}}$\\[2pt]
        Associated-episode rate and conditional durations: $\nu_k^{\mathrm{A}}$, $\overline{H}_{\mathrm{ev},k}^{\mathrm{A}}$, $\overline{H}_{\mathrm{ep},k}^{\mathrm{A}}$\\[2pt]
        Annual attributed downtime: $H_{\mathrm{ann},k}^{\mathrm{A}}$}
    };
    \node[accountbox] (exposure) at (14.515, -6.75) {
        \textbf{Compatible exposure}\\[1pt]
        $E_k$\\[1pt]
        {\thesisdesc Fleet or topology-eligible turbine-time (zero-event WTGs included)}
    };

    \node[fmeabox] (fmea) at (2.567, -10.15) {
        \textbf{Primary burden FMEA (retained)}\\[2pt]
        {\thesisdesc Positive-burden modes ($E_f > 0$, $H_f^{\mathrm{A}} > 0$) ranked by $B_f^{\mathrm{obs}} = O_f^{\mathrm{M}} S_f^{\mathrm{obs}} = H_f^{\mathrm{A}}/E_f$; independent system context ($B_g^{\mathrm{obs}}$)}
    };
    \node[statusbox] (nonranked) at (8.200, -10.15) {
        \textbf{Unranked evidence-status routes}\\[2pt]
        {\thesisdesc Resolved-zero ($N_f^{\mathrm{R}} > 0$ with $N_f^{\mathrm{A}} = 0$, or alarm-only $N_f^{\mathrm{A}} > 0$ with $H_f^{\mathrm{A}} = 0$); wholly unresolved ($N_f^{\mathrm{R}} = 0$)}
    };
    \node[flaggedbox] (flagged) at (13.833, -10.15) {
        \textbf{Quarantined flagged domain \& audits}\\[2pt]
        {\thesisdesc 213~flagged contexts (including one withheld-applicability case) kept outside main ranking; fleet and mode sensitivity audits}
    };

    \begin{scope}[on background layer]
        \draw[bandbox]
            ($(handover.north west)+(-0.82, 0.18)$)
            rectangle
            ($(registers.south east)+(0.55, -0.18)$);
        \node[bandlabel] at ($(handover.west)+(-0.42, 0)$) {1. Inputs \&\\Handover};

        \draw[bandbox]
            ($(maintenance.north west)+(-0.82, 0.18)$)
            rectangle
            ($(exposure.south east)+(0.55, -0.18)$);
        \node[bandlabel] at ($0.5*(maintenance.west)+0.5*(measures.west)+(-0.42, 0)$) {2. Event-to-Episode\\Accounting};

        \draw[bandbox]
            ($(fmea.north west)+(-0.82, 0.18)$)
            rectangle
            ($(flagged.south east)+(0.55, -0.18)$);
        \node[bandlabel] at ($(fmea.west)+(-0.42, 0)$) {3. Burden FMEA\\\& Governance};
    \end{scope}

    \coordinate (streams_down) at (streams.south |- maintenance.north);
    \coordinate (bus12) at ($0.5*(streams.south)+0.5*(streams_down)$);
    \coordinate (reg_bus) at (registers.south |- bus12);
    \coordinate (rail_ref) at (duration.east |- bus12);
    \draw[thesis_arrow] (handover.south) -- (handover.south |- maintenance.north);
    \draw[thesis_arrow] (streams.south) -- (bus12) -| (attributed.north);
    \draw[thesis_arrow] (bus12) -| (episodes.north);
    \draw[thesis_arrow] (registers.south) -- (reg_bus) -- ($(rail_ref)+(0.28, 0)$) |- (exposure.east);

    \coordinate (dur_down) at (duration.south |- measures.north);
    \coordinate (bus2int) at ($0.5*(duration.south)+0.5*(dur_down)$);
    \coordinate (dur_exit) at ([xshift=-0.85cm]duration.south);
    \draw[thesis_arrow] (maintenance.east) -- (attributed.west);
    \draw[thesis_arrow] (attributed.east) -- (episodes.west);
    \draw[thesis_arrow] (episodes.east) -- (duration.west);
    \draw[thesis_arrow] (maintenance.south) -- (maintenance.south |- measures.north);
    \draw[thesis_arrow] (attributed.south) -- (attributed.south |- measures.north);
    \draw[thesis_arrow] (episodes.south) -- (episodes.south |- measures.north);
    \draw[thesis_arrow] (dur_exit) -- (dur_exit |- bus2int) -| ([xshift=-0.45cm]measures.north east);
    \draw[thesis_arrow] (exposure.west) -- (measures.east);

    \coordinate (meas_exit) at (nonranked.north |- measures.south);
    \coordinate (bus23) at ($0.5*(meas_exit)+0.5*(nonranked.north)$);
    \draw[thesis_arrow] (meas_exit) -- (bus23) -| (fmea.north);
    \draw[thesis_arrow] (bus23) -- (nonranked.north);
    \draw[thesis_arrow] (bus23) -| (flagged.north);

\end{tikzpicture}
    \caption[End-to-end analytical architecture and accounting framework]{Three-band architecture linking multi-source inputs (Band~1), event-to-episode accounting and exposure normalisation (Band~2), and burden-based FMEA with multi-track governance (Band~3). Eligible events $N_k^{\mathrm{M}}$ partition into resolved ($N_k^{\mathrm{R}}$, including attributed $N_k^{\mathrm{A}}$) and unresolved ($N_k^{\mathrm{U}}$) outcomes. $B_g^{\mathrm{obs}}$: retained parent-system burden; $N_f^{\mathrm{R}}$: resolved mode events; CMMS: computerised maintenance management system; WTG: wind turbine generator; SCADA: supervisory control and data acquisition; FMEA: failure modes and effects analysis.}
    \label{fig:event_episode_accounting}
\end{figure}
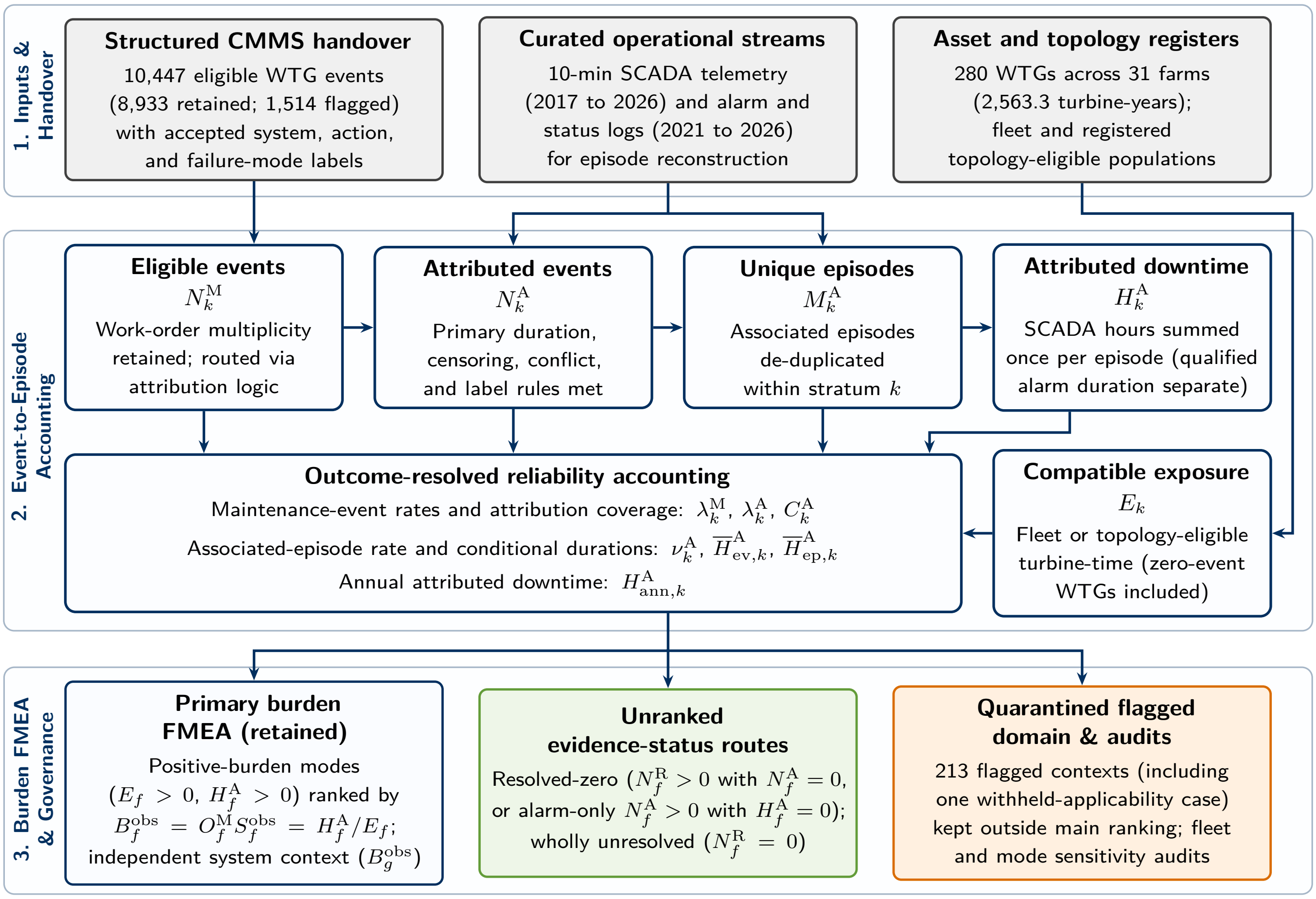

Figure~\ref{fig:event_episode_accounting} outlines the three-band architecture of the framework. Band~1 holds the curated multi-source inputs, Band~2 converts them into exposure-normalised, outcome-resolved reliability measures, and Band~3 applies multi-track FMEA governance and sensitivity audits.

Throughout Sections~\ref{sec:methodology} and~\ref{sec:results}, subscript $k$ denotes a general stratum (system group, action, or failure-mode context), $f$ a failure-mode context, and $g$ a parent system. Unindexed symbols denote fleet quantities or the locally identified stratum. Four distinct counting units separate maintenance administration from turbine unavailability:

\begin{itemize}[nosep]
    \item \textbf{Eligible maintenance event ($N_k^{\mathrm{M}}$):} One in-window WTG CMMS work order on a registered turbine with a retained or flagged profile (Subsection~\ref{subsec:semantic_handover}). Retaining work-order multiplicity means $N_k^{\mathrm{M}}$ counts eligible records rather than verified physical failures.

    \item \textbf{Attributed maintenance event ($N_k^{\mathrm{A}}$):} An eligible event that meets the episode-association, duration, censoring, non-conflict, and label-compatibility rules in Subsections~\ref{subsec:episode_reconstruction} and~\ref{subsec:association_attribution}. All other eligible events remain visible as resolved non-attributed or unresolved outcomes.

    \item \textbf{Operational episode and associated operational episode ($M_k^{\mathrm{A}}$):} An operational episode is a non-generation interval reconstructed independently of maintenance records. An associated operational episode is one linked to an attributed event. With $\mathcal{M}_k^{\mathrm{A}}$ denoting the unique associated episodes in stratum $k$, within-stratum de-duplication counts each episode once ($M_k^{\mathrm{A}} = |\mathcal{M}_k^{\mathrm{A}}|$).

    \item \textbf{Attributed downtime ($H_k^{\mathrm{A}}$):} SCADA-observed non-generation hours summed once per unique associated episode, $H_k^{\mathrm{A}} = \sum_{i \in \mathcal{M}_k^{\mathrm{A}}} H_i$ (h), where $H_i$ is the SCADA duration of episode $i$. Qualified alarm duration is tracked separately.
\end{itemize}

Attributed downtime thus measures maintenance-linked operational unavailability under declared rules, not active repair time or administrative work-order span. Because \texttt{Action\_Finish} can reflect retrospective closure and valid orders can have zero administrative span, \texttt{Action\_Start} and \texttt{Action\_Finish} guide the candidate search but do not define episode bounds or hours.

\subsection{Operating-state and operational-episode reconstruction}
\label{subsec:episode_reconstruction}

Episodes are reconstructed primarily from 10-minute SCADA telemetry (Subsection~\ref{subsec:archives_curation}). Usable active power defines \texttt{Power\_State} (\texttt{generating}, \texttt{non\_generating}, or \texttt{unknown}), and applicable speed channels supply \texttt{Motion\_Evidence}. Either known state establishes operational observability. \texttt{Motion\_Evidence} checks consistency but does not override \texttt{Power\_State} during rotor idling (\texttt{rotating} while \texttt{non\_generating}). Nacelle \texttt{Wind\_Regime} supplies wind context relative to cut-in and cut-out, but it does not by itself classify non-generation as maintenance downtime.

Contiguous same-state power intervals are run-length encoded into candidate telemetry episodes. Under the reference setting, a non-generation episode requires at least 30~min of observed \texttt{non\_generating} intervals. Up to 20~min of \texttt{unknown} power evidence may be bridged within a continuous non-generation run; bridged intervals remain flagged and add zero hours to duration. Any usable \texttt{generating} interval splits an episode, so brief restarts or test runs never inflate unavailability. Such an interval does not, however, establish sustained operation, which requires a separate run of at least 30~consecutive generating minutes.

Alarm and status logs (2021 to 2026) form a secondary source. Overlapping or contiguous same-turbine records are merged only when the alarm code, canonical \texttt{Alarm\_Report}, and all categorical attributes match; positive gaps are not bridged. An alarm episode opens at an unambiguous \texttt{Stop} and closes at the start of the next unambiguous \texttt{Run} lasting at least 30~min. \texttt{Communication Loss} and \texttt{Multi-status/Unresolved} (concurrent \texttt{Run} and \texttt{Stop}) count as unavailable or conflicting evidence.

Usable SCADA telemetry takes precedence wherever both streams exist. A compatible alarm episode may bridge a telemetry gap only when it covers the full gap, with boundary handoff offsets (source joins) $\le 60~\mathrm{min}$ and independent boundary support; the bridged span is tracked separately as qualified alarm duration. Alarm-only episodes are retained where telemetry is absent, but never where telemetry disagrees. Complete alarm-only associations can therefore satisfy $N_k^{\mathrm{A}}$ and $M_k^{\mathrm{A}}$ while contributing zero primary SCADA hours ($H_i = 0$). Source-specific censoring applies whenever an episode crosses an archive boundary, such as 1~January 2021 for the alarm-and-status archive. Censored alarm-only spans cannot supply complete duration, whereas censored alarm records do not invalidate an independently bounded telemetry episode.

\subsection{Maintenance-event association, equipment compatibility, and attribution logic}
\label{subsec:association_attribution}

Given roughly 41\% hour-boundary heaping against a 20.82-day median inter-start gap (Subsection~\ref{subsec:archives_curation}), candidate linkage uses bounded windows rather than exact timestamp coincidence. Under the reference rule, a same-turbine episode qualifies if it overlaps a positive intervention span $\le 24~\mathrm{h}$ or lies within $\pm 24~\mathrm{h}$ of \texttt{Action\_Start} or \texttt{Action\_Finish}. The span limit prevents prolonged administrative spans from matching by overlap alone, while the proximity rule retains zero-duration orders. Evidence assessment uses the archive-clipped union of $\pm 24~\mathrm{h}$ windows around both anchors (plus any positive span $\le 24~\mathrm{h}$); this evidence window is held fixed across matching-tolerance sensitivity tests.

At most one episode is selected per event through the seven-criterion lexicographic precedence in Table~\ref{tab:ch5_association_precedence}, which prevents consolidated work orders from contributing multiple stoppages. Under priority~2, post-episode activity is preferred to pre-episode activity because fault repairs and retrospective entries typically follow a trip. Boundary distance (priority~3) is the gap between the nearest endpoints for non-overlapping candidates, or the shortest absolute separation between any intervention and episode bound when direct overlap is ineligible. Temporal rules take precedence over equipment and semantic rules. Ties that persist across all seven criteria remain unresolved, without identifier tie-breaking.

\begin{table}[!htbp]
    \centering
    \caption[Maintenance-event and operational-episode association precedence]{Seven-criterion precedence selecting at most one operational episode per eligible maintenance event.}
    \label{tab:ch5_association_precedence}
    \footnotesize
    \setlength{\tabcolsep}{5pt}
    \renewcommand{\arraystretch}{1.18}
    \begin{tabularx}{\linewidth}{@{} c >{\RaggedRight\arraybackslash}p{5.2cm} >{\RaggedRight\arraybackslash}X @{} }
        \toprule
        \textbf{Priority} & \textbf{Criterion} & \textbf{Accepted direction} \\
        \midrule
        1 & Direct intervention overlap & Eligible only where recorded intervention duration is positive and $\le 24$~h. \\
        2 & Intervention and episode relation & Activity during the episode, then after it, then before it. \\
        3 & Boundary distance & Shortest eligible distance between intervention and episode boundaries. \\
        4 & Operational or equipment conflict & Non-conflicting evidence before conflicting evidence. \\
        5 & Equipment compatibility & Exact, then compatible, then unspecified or multiply mapped evidence. \\
        6 & Failure-profile compatibility & Greater compatibility with the accepted failure-mode profile. \\
        7 & Maintenance-action compatibility & Greater compatibility with the accepted maintenance action. \\
        \bottomrule
    \end{tabularx}

    \vspace{2pt}
    \begin{minipage}{\linewidth}
        \footnotesize
        \textit{Note:} Each criterion applies only when all preceding criteria tie; full seven-criterion ties remain unresolved.
    \end{minipage}
\end{table}

Label compatibility tests consistency with an event's accepted system, action, and failure-mode labels. It breaks residual ties (priorities~5 to~7) and gates label-specific attribution, but it neither validates semantic labels nor establishes physical causation. For priorities~6 and~7, deterministic matching compares episode alarm evidence roles and downtime reasons against the four profile fields (priority~6) and the full action label (priority~7). Matching proceeds across exact-match, shared concept-synonym, and unspecified tiers and never treats absent overlap as conflict.

Alarm equipment tags are mapped to the modified RDS-PP taxonomy jointly from \texttt{Reported\_System} and \texttt{Reported\_Component}, and independently from \texttt{System\_on\_Maintenance}. Because SCADA telemetry lacks component tags and eligibility requires non-conflict rather than positive corroboration, telemetry-only and semantically unspecified episodes remain compatible unless contradicted. Only a specific local \texttt{Repair} or \texttt{Maintenance} alarm record naming incompatible equipment forms a material conflict blocking primary attribution.

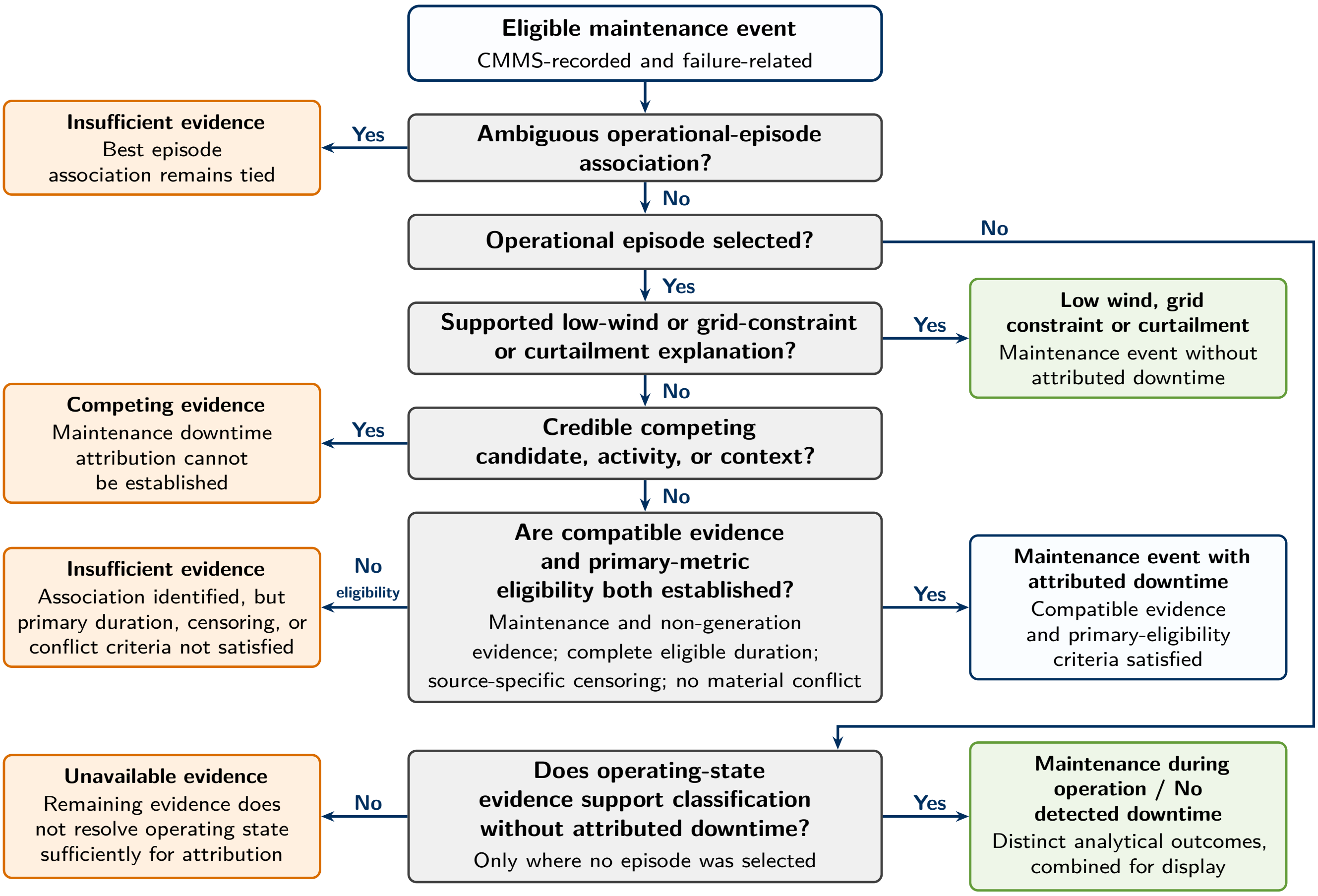
\begin{figure}[!htbp]
    \centering
    \begin{tikzpicture}[
    node distance=0.42cm and 1.15cm,
    startbox/.style={
        thesis_container,
        thesis_font_sub,
        text width=0.32\textwidth,
        minimum height=0.78cm,
        inner xsep=6pt,
        inner ysep=5pt
    },
    decisionbox/.style={
        thesis_procbox,
        thesis_font_sub,
        text width=0.32\textwidth,
        minimum height=0.72cm,
        inner xsep=6pt,
        inner ysep=4pt
    },
    attributedbox/.style={
        rectangle,
        rounded corners=3pt,
        line width=0.9pt,
        draw=ThemeNavy,
        fill=ThemeIceBlue!60,
        text width=0.21\textwidth,
        inner sep=5pt,
        thesis_font_desc,
        align=center
    },
    nondowntimebox/.style={
        rectangle,
        rounded corners=3pt,
        line width=0.9pt,
        draw=ThemeGreen!85!black,
        fill=ThemeGreen!12,
        text width=0.21\textwidth,
        inner sep=5pt,
        thesis_font_desc,
        align=center
    },
    unresolvedbox/.style={
        rectangle,
        rounded corners=3pt,
        line width=0.9pt,
        draw=orange!85!black,
        fill=orange!12,
        text width=0.21\textwidth,
        inner sep=5pt,
        thesis_font_desc,
        align=center
    },
    edgeword/.style={
        font=\sffamily\scriptsize\bfseries,
        text=ThemeNavy,
        inner sep=0pt
    }
]

    \node[startbox] (start) {
        \textbf{Eligible maintenance event}\\[1pt]
        {\thesisdesc CMMS-recorded and failure-related}
    };

    \node[decisionbox, below=of start] (association) {
        \textbf{Ambiguous operational-episode association?}
    };
    \node[unresolvedbox, left=of association] (unresolved) {
        \textbf{Insufficient evidence}\\[1pt]
        Best episode association remains tied
    };

    \node[decisionbox, below=of association] (selection) {
        \textbf{Operational episode selected?}
    };

    \node[decisionbox, below=of selection] (environment) {
        \textbf{Supported low-wind or grid-constraint or curtailment explanation?}
    };
    \node[nondowntimebox, right=of environment] (external) {
        \textbf{Low wind, grid constraint or curtailment}\\[1pt]
        Maintenance event without attributed downtime
    };

    \node[decisionbox, below=of environment] (competing) {
        \textbf{Credible competing candidate, activity, or context?}
    };
    \node[unresolvedbox, left=of competing] (competingout) {
        \textbf{Competing evidence}\\[1pt]
        Maintenance downtime attribution cannot be established
    };

    \node[decisionbox, below=of competing] (compatible) {
        \textbf{Are compatible evidence and primary-metric eligibility both established?}\\[1pt]
        {\thesisdesc Maintenance and non-generation evidence; complete eligible duration; source-specific censoring; no material conflict}
    };

    \node[decisionbox, below=0.62cm of compatible] (operation) {
        \textbf{Does operating-state evidence support classification without attributed downtime?}\\[1pt]
        {\thesisdesc Only where no episode was selected}
    };
    \node[attributedbox, right=of compatible] (attributed) {
        \textbf{Maintenance event with attributed downtime}\\[1pt]
        Compatible evidence and primary-eligibility criteria satisfied
    };

    \node[unresolvedbox, left=of compatible] (nonprimary) {
        \textbf{Insufficient evidence}\\[1pt]
        Association identified, but primary duration, censoring, or conflict criteria not satisfied
    };

    \node[nondowntimebox, right=of operation] (operationout) {
        \textbf{Maintenance during operation / No detected downtime}\\[1pt]
        Distinct analytical outcomes, combined for display
    };

    \node[unresolvedbox, left=of operation] (unavailable) {
        \textbf{Unavailable evidence}\\[1pt]
        Remaining evidence does not resolve operating state sufficiently for attribution
    };

    \draw[thesis_arrow] (start) -- (association);
    \draw[thesis_arrow] (association) -- node[edgeword, midway, above=2pt] {Yes} (unresolved);
    \draw[thesis_arrow] (association) -- node[edgeword, midway, right=3pt] {No} (selection);
    \draw[thesis_arrow] (selection) -- node[edgeword, midway, right=3pt] {Yes} (environment);
    \coordinate (noepisodeentry) at ([xshift=-0.6cm]operation.north east);
    \draw[thesis_arrow] (selection.east)
        -- node[edgeword, near start, above=2pt] {No}
        ([xshift=0.35cm]external.east |- selection.east)
        |- ([yshift=0.31cm]noepisodeentry)
        -- (noepisodeentry);

    \draw[thesis_arrow] (environment) -- node[edgeword, midway, above=2pt] {Yes} (external);
    \draw[thesis_arrow] (environment) -- node[edgeword, midway, right=3pt] {No} (competing);

    \draw[thesis_arrow] (competing) -- node[edgeword, midway, above=2pt] {Yes} (competingout);
    \draw[thesis_arrow] (competing) -- node[edgeword, midway, right=3pt] {No} (compatible);

    \draw[thesis_arrow] (compatible) -- node[edgeword, midway, above=2pt] {Yes} (attributed);
    \draw[thesis_arrow] (compatible) -- node[edgeword, midway, above=2pt, align=center] {No\\{\tiny eligibility}} (nonprimary);

    \draw[thesis_arrow] (operation) -- node[edgeword, midway, above=2pt] {Yes} (operationout);
    \draw[thesis_arrow] (operation) -- node[edgeword, midway, above=2pt] {No} (unavailable);

\end{tikzpicture}
    \caption[Maintenance-event attribution decision logic]{Mutually exclusive attribution sequence for eligible maintenance events; external explanations are grouped for compactness, and \emph{No eligibility} covers duration, censoring, or conflict failures. CMMS: computerised maintenance management system.}
    \label{fig:attribution_decision_logic}
\end{figure}

Each eligible event receives one mutually exclusive outcome via Figure~\ref{fig:attribution_decision_logic} (items~2 to~4 below for linked events; item~5 for unlinked events):

\begin{enumerate}[nosep]
    \item \textbf{Ambiguous association:} Unresolved seven-criterion ties receive \emph{Insufficient evidence}.

    \item \textbf{Supported external explanation (selected episode):} External causes take precedence and receive no attributed downtime. \emph{Low wind} requires every contributing telemetry episode to have $\ge 80\%$ of known wind measurements below cut-in, positive wind support, and no state conflicts or (from 2021) fault alarms. \emph{Grid constraint or curtailment} requires explicit semantic, alarm, or farm-wide curtailment evidence distinct from turbine electrical faults. Combined cases receive \emph{Low wind \& Grid constraint or curtailment}.

    \item \textbf{Competing evidence (selected episode):} Credible competing candidates, concurrent activity, or multi-order episode sharing across different system or failure-mode labels yields \emph{Competing evidence}. Same-mode episode sharing remains eligible and is de-duplicated within each stratum.

    \item \textbf{Primary attribution eligibility (selected episode):} Events with compatible evidence, complete duration, satisfied censoring rules, and non-conflict across equipment, profile, and action labels receive \emph{Maintenance event with attributed downtime}, so fleet and stratum counts reconcile identically. Remaining linked events receive \emph{Insufficient evidence}.

    \item \textbf{Local operating-state resolution (no episode selected):} The maintenance reference is $[\texttt{Action\_Start}, \texttt{Action\_Finish})$ when this span is positive and $\le 24~\mathrm{h}$; for zero-duration or $> 24~\mathrm{h}$ spans, it is the archive-clipped union of $\pm 30~\mathrm{min}$ anchor windows. \emph{Maintenance during operation} applies in either of two cases: $\ge 30$~consecutive generating minutes overlap the reference by $\ge 30~\mathrm{min}$ (excluding positive spans $< 30~\mathrm{min}$), or alarm \texttt{Run} intervals ($\ge 30~\mathrm{min}$ longest and total) cover $\ge 80\%$ of the reference. Otherwise, \emph{No detected downtime} applies when $\ge 80\%$ observable telemetry across the evidence window, or qualified local alarm evidence, shows no non-generation; this outcome is grouped with \emph{Maintenance during operation} in summary displays. Residual cases receive \emph{Unavailable evidence}.
\end{enumerate}

Independently of outcome, each event also carries one operational source-support class (Table~\ref{tab:ch5_source_support_classes}). The class records stream provenance, not calibrated confidence (empirically verified outcome probabilities). Alarm-supported classes (\texttt{S2-A}, alarms without usable telemetry, and \texttt{S3}, telemetry plus alarms) occur only from 2021 onwards.

\begin{table}[!htbp]
    \centering
    \caption[Operational-evidence source-support classes]{Mutually exclusive source-support classes for maintenance-event attribution outcomes.}
    \label{tab:ch5_source_support_classes}
    \footnotesize
    \setlength{\tabcolsep}{6pt}
    \renewcommand{\arraystretch}{1.2}
    \begin{tabularx}{\linewidth}{@{} l >{\RaggedRight\arraybackslash}X @{} }
        \toprule
        \textbf{Class} & \textbf{Operational evidence used} \\
        \midrule
        \texttt{S1-C} & CMMS only; neither SCADA telemetry nor qualified alarm evidence supported the outcome. \\
        \texttt{S2-T} & SCADA telemetry supported the outcome without relying on alarm evidence. \\
        \texttt{S2-A} & Qualified alarm evidence supported the outcome where SCADA telemetry was insufficient. \\
        \texttt{S3} & Both SCADA telemetry and qualified alarm evidence supported the outcome. \\
        \bottomrule
    \end{tabularx}

    \vspace{2pt}
    \begin{minipage}{\linewidth}
        \footnotesize
        \textit{Note:} Prefixes indicate contributing streams (\texttt{S1}: CMMS only; \texttt{S2}: CMMS plus telemetry \texttt{T} or alarms \texttt{A}; \texttt{S3}: all three). CMMS: computerised maintenance management system; SCADA: supervisory control and data acquisition.
    \end{minipage}
\end{table}

\subsection{Exposure normalisation and empirical FMEA burden formulation}
\label{subsec:exposure_burden}

Rates and annual downtime are normalised by compatible exposure $E$ ($E_k$ for stratum $k$; $E_f$ for mode $f$). Exposure measures commissioned calendar turbine-years across an applicable population of $J$ turbines, from $t_{\mathrm{start},j}$ (the latest of 1~January 2017 UTC, commissioning, and CMMS start) to $t_{\mathrm{end}}$ (1~March 2026 UTC):
\begin{equation}
    E = \sum_{j=1}^{J} \frac{t_{\mathrm{end}} - t_{\mathrm{start},j}}{8{,}766~\mathrm{h/yr}},
    \label{eq:ch5_compatible_exposure}
\end{equation}
using the Julian year ($365.25~\mathrm{d/yr} \times 24~\mathrm{h/d} = 8{,}766~\mathrm{h/yr}$), with $t_{\mathrm{end}} - t_{\mathrm{start},j}$ in hours. Because CMMS work orders anchor the event denominator, SCADA gaps and the 2021 alarm start do not reduce $E$. Source gaps are captured instead through observability, outcomes, and provenance classes.

Fleet, system, and action strata use full-fleet exposure ($J = 280$; $E = 2{,}563.3$~turbine-years). Failure-mode contexts use registered topology-eligible exposure $E_f$ (hereafter registered applicable exposure), derived from the complete asset registers including zero-event turbines (Subsection~\ref{subsec:portfolio_topologies}). Geared units ($J_f = 273$) govern gearbox codes (\texttt{MDK20}, \texttt{MDK51}, \texttt{MDK52}, and descendants), and matching generator, pitch, and yaw-brake (\texttt{MDL20}) topologies govern their respective scopes. Full-fleet structural modes, such as yaw-gearbox housings, remain unrestricted ($J_f = 280$). The registers lack component installation and replacement histories, so conditional rates measure activity within a declared technical cohort rather than component hazard functions (age- or operating-time-dependent failure rates).

For stratum $k$, the eligible-event rate $\lambda_k^{\mathrm{M}}$, attributed-event rate $\lambda_k^{\mathrm{A}}$ (events/turbine-year), and attribution coverage $C_k^{\mathrm{A}}$ (attributed share, reported in \%) are
\begin{equation}
    \lambda_k^{\mathrm{M}} = \frac{N_k^{\mathrm{M}}}{E_k},
    \qquad
    \lambda_k^{\mathrm{A}} = \frac{N_k^{\mathrm{A}}}{E_k},
    \qquad
    C_k^{\mathrm{A}} = \frac{N_k^{\mathrm{A}}}{N_k^{\mathrm{M}}},
    \label{eq:ch5_event_accounting}
\end{equation}
where $N_k^{\mathrm{M}}$ and $N_k^{\mathrm{A}}$ retain event multiplicity, and $C_k^{\mathrm{A}}$ reflects the attributed outcome share rather than a fault-detection probability. Two conditional mean durations, per attributed event $\overline{H}_{\mathrm{ev},k}^{\mathrm{A}}$ (h/attributed event) and per episode $\overline{H}_{\mathrm{ep},k}^{\mathrm{A}}$ (h/episode), together with the associated-episode rate $\nu_k^{\mathrm{A}}$ (episodes/turbine-year), are defined as
\begin{equation}
    \overline{H}_{\mathrm{ev},k}^{\mathrm{A}} = \frac{H_k^{\mathrm{A}}}{N_k^{\mathrm{A}}},
    \qquad
    \nu_k^{\mathrm{A}} = \frac{M_k^{\mathrm{A}}}{E_k},
    \qquad
    \overline{H}_{\mathrm{ep},k}^{\mathrm{A}} = \frac{H_k^{\mathrm{A}}}{M_k^{\mathrm{A}}}.
    \label{eq:ch5_episode_accounting}
\end{equation}
These conditional means diverge whenever work orders share an episode ($N_k^{\mathrm{A}} > M_k^{\mathrm{A}}$). Combining rate and conditional duration gives annual attributed downtime $H_{\mathrm{ann},k}^{\mathrm{A}}$ (h/turbine-year):
\begin{equation}
    H_{\mathrm{ann},k}^{\mathrm{A}}
    = \frac{H_k^{\mathrm{A}}}{E_k}
    = \lambda_k^{\mathrm{A}}\overline{H}_{\mathrm{ev},k}^{\mathrm{A}}
    = \nu_k^{\mathrm{A}}\overline{H}_{\mathrm{ep},k}^{\mathrm{A}}.
    \label{eq:ch5_annual_attributed_downtime}
\end{equation}
Independent within-stratum episode de-duplication and differing exposures make $H_{\mathrm{ann},k}^{\mathrm{A}}$ non-additive across modes, systems, actions, and cohorts.

To ground FMEA empirically~\cite{iec_fmea_2018,dinmohammadi_fuzzy-fmea_2013,scheu_systematic_2019}, each failure-mode context $f$ pairs its four-field profile~\cite{malyi_wind_2026} with observed unavailability. Each context is uniquely keyed by system group, system code, mode label, review cohort, and applicable population. The profile's common mechanisms, possible symptoms, and candidate causes synthesise representative maintenance context; they differ from a verified failure mechanism, which denotes an underlying physical degradation process. Empirical occurrence $O_f^{\mathrm{M}}$ (events/applicable turbine-year) and observed operational severity $S_f^{\mathrm{obs}}$ (h/eligible event) use all $N_f^{\mathrm{M}}$ eligible work orders, so non-stoppage demand remains visible and prolonged outages remain untrimmed:
\begin{align}
    O_f^{\mathrm{M}} &= \lambda_f^{\mathrm{M}} = \frac{N_f^{\mathrm{M}}}{E_f}, \label{eq:ch6_occurrence} \\
    S_f^{\mathrm{obs}} &= \frac{H_f^{\mathrm{A}}}{N_f^{\mathrm{M}}} = C_f^{\mathrm{A}}\overline{H}_{\mathrm{ev},f}^{\mathrm{A}}, \label{eq:ch6_observed_severity}
\end{align}
where the direct ratio for $S_f^{\mathrm{obs}}$ holds for $N_f^{\mathrm{M}} > 0$ (giving zero when $N_f^{\mathrm{A}} = 0$) and the product form holds when $N_f^{\mathrm{A}} > 0$. Multiplying occurrence and severity cancels $N_f^{\mathrm{M}}$ and yields the observed annual burden $B_f^{\mathrm{obs}}$ (h/applicable turbine-year)~\cite{ozturk_failure_2018}:
\begin{equation}
    B_f^{\mathrm{obs}}
    = O_f^{\mathrm{M}} S_f^{\mathrm{obs}}
    = \frac{N_f^{\mathrm{M}}}{E_f}\frac{H_f^{\mathrm{A}}}{N_f^{\mathrm{M}}}
    = \frac{H_f^{\mathrm{A}}}{E_f}
    = H_{\mathrm{ann},f}^{\mathrm{A}}.
    \label{eq:ch6_observed_burden}
\end{equation}
In line with physical-criticality alternatives in IEC~60812~\cite{iec_fmea_2018,huang_failure_2020,tazi_using_2017}, $B_f^{\mathrm{obs}}$ removes ordinal RPN distortion while preserving the $(O_f^{\mathrm{M}}, S_f^{\mathrm{obs}})$ decomposition. An empirical detectability multiplier ($D$), which would measure actionable precursor lead time before functional loss~\cite{iec_fmea_2018,scheu_systematic_2019}, is omitted for three reasons: the CMMS extract lacks full preventive or inspection records, CMS sensor histories are absent, and alarm and status logs (from 2021) lack validated mode-specific lead times~\cite{ozturk_failure_2018}.

Primary prioritisation ranks retained positive-burden contexts ($E_f > 0$, $H_f^{\mathrm{A}} > 0$) by unrounded $B_f^{\mathrm{obs}}$ using competition ranking, in which tied contexts share a rank and subsequent positions are skipped. The resulting failure-mode (\texttt{FM}) identifiers, numbered from \texttt{FM1}, stay fixed across sensitivity tests. Independent parent-system burdens $B_g^{\mathrm{obs}} = H_g^{\mathrm{A}}/E$ use retained events de-duplicated within system $g$ over full-fleet exposure and carry system-rank (\texttt{SR}) identifiers from \texttt{SR1} onwards.

\subsection{Evidence-status governance and sensitivity design}
\label{subsec:evidence_sensitivity_design}

The retained and flagged cohorts (Subsection~\ref{subsec:semantic_handover}) are evaluated separately. Within each cohort, every context satisfies an exact outcome partition across attributed ($N_f^{\mathrm{A}}$), resolved non-attributed ($N_f^{\mathrm{R}\setminus\mathrm{A}} = N_f^{\mathrm{R}} - N_f^{\mathrm{A}}$), and unresolved ($N_f^{\mathrm{U}}$) events, where $N_f^{\mathrm{R}}$ counts all resolved events:
\begin{equation}
    N_f^{\mathrm{M}} = N_f^{\mathrm{A}} + N_f^{\mathrm{R}\setminus\mathrm{A}} + N_f^{\mathrm{U}} = N_f^{\mathrm{R}} + N_f^{\mathrm{U}}.
    \label{eq:ch6_outcome_partition}
\end{equation}
Restricting occurrence and severity to resolved events ($N_f^{\mathrm{R}} > 0$) cancels $N_f^{\mathrm{R}}$ identically and leaves $B_f^{\mathrm{obs}}$ unchanged, so $B_f^{\mathrm{obs}}$ is a conservative observed lower bound wherever $N_f^{\mathrm{U}} > 0$. Each context enters one of five mutually exclusive evidence statuses. Zero imputation is disabled, so non-stoppage monitoring or safety risks are not dismissed:

\begin{enumerate}[nosep]
    \item \textbf{Positive burden ($E_f > 0$, $H_f^{\mathrm{A}} > 0$):} Ranked under \texttt{FM} (retained) or diagnostic \texttt{FLAG} (flagged).

    \item \textbf{Resolved, no attributed event ($N_f^{\mathrm{R}} > 0$, $N_f^{\mathrm{A}} = 0$):} Unranked resolved-zero burden ($S_f^{\mathrm{obs}} = B_f^{\mathrm{obs}} = 0$; $\overline{H}_{\mathrm{ev},f}^{\mathrm{A}}$ undefined).

    \item \textbf{Attributed, zero primary SCADA hours ($N_f^{\mathrm{A}} > 0$, $H_f^{\mathrm{A}} = 0$):} Unranked resolved-zero primary burden from complete alarm-only episodes (qualified alarm duration tracked separately).

    \item \textbf{All outcomes unresolved ($N_f^{\mathrm{R}} = 0$):} Unranked with no published burden, so absent confirmation is never misread as verified zero downtime.

    \item \textbf{Undefined applicable exposure:} Supersedes hours-based statuses when the profile and registered topology conflict. Conditional measures and ranks are withheld, while counts, hours, and fleet comparators remain inspectable.
\end{enumerate}

Three sensitivity analyses test robustness. The first sets the minimum non-generation duration to 10~min and 60~min instead of 30~min, holding $\pm 24~\mathrm{h}$ matching and the 30~min sustained-generation rule fixed. The second sets the symmetric matching tolerance to $\pm 12~\mathrm{h}$ and $\pm 48~\mathrm{h}$ instead of $\pm 24~\mathrm{h}$ on the 30~min episode catalogue, holding the $\pm 24~\mathrm{h}$ evidence windows fixed. With the reference setting, these two analyses form five one-factor scenarios. The third replaces registered applicable exposure with full-fleet exposure ($B_{\mathrm{fleet},f}^{\mathrm{obs}} = H_f^{\mathrm{A}}/E$) at fixed membership and hours.

\section{Results}
\label{sec:results}

Subsections~\ref{subsec:fleet_attribution_audit} to~\ref{subsec:failure_mode_rate_profiles} evaluate the full 10,447-event eligible WTG population. Subsections~\ref{subsec:fmea_burden_prioritisation} to~\ref{subsec:nonranked_evidence_screening} then apply the review-cohort boundary for burden-based FMEA, sensitivity testing, and unranked screening.

\subsection{Fleet-wide attribution audit and operational evidence support}
\label{subsec:fleet_attribution_audit}

Across 280~turbines and 2,563.3~commissioned turbine-years, the 10,447~eligible WTG work orders yield $\lambda^{\mathrm{M}} = 4.076$~events per turbine-year (Table~\ref{tab:ch5_fleet_reliability_summary}). Of these, 2,951~events (28.2\%; $\lambda^{\mathrm{A}} = 1.151$) satisfy primary attribution. They link to 2,890~unique episodes ($\nu^{\mathrm{A}} = 1.127$; 61~shared-episode orders) and 16,132.50~SCADA-observed hours, giving $H_{\mathrm{ann}}^{\mathrm{A}} = 6.294$~h per turbine-year. Because few orders share an episode, the conditional means per attributed event ($\overline{H}_{\mathrm{ev}}^{\mathrm{A}} = 5.467$~h) and per episode ($\overline{H}_{\mathrm{ep}}^{\mathrm{A}} = 5.582$~h) differ by only about 2\%.

\begin{table}[!htbp]
    \centering
    \caption[Fleet-wide reliability and attribution summary]{Fleet-wide maintenance-event, episode, duration, and attribution-coverage measures across all 10,447~eligible WTG events (2,563.3~turbine-years).}
    \label{tab:ch5_fleet_reliability_summary}
    \footnotesize
    \setlength{\tabcolsep}{5pt}
    \renewcommand{\arraystretch}{1.05}
    \begin{tabularx}{\linewidth}{@{} >{\RaggedRight\arraybackslash}X c r >{\RaggedRight\arraybackslash}p{3.5cm} @{} }
        \toprule
        \textbf{Measure} & \textbf{Symbol} & \textbf{Estimate} & \textbf{Unit} \\
        \midrule
        \multicolumn{4}{@{}l@{}}{\underline{\strut\textit{Eligible maintenance-event population}}} \\
        \addlinespace[1pt]
        Eligible CMMS-recorded failure-related maintenance events & $N^{\mathrm{M}}$ & 10,447 & events \\
        CMMS-recorded failure-related maintenance-event rate & $\lambda^{\mathrm{M}}$ & 4.076 & events/turbine-year \\
        \midrule
        \multicolumn{4}{@{}l@{}}{\underline{\strut\textit{Primary attributed-event accounting}}} \\
        \addlinespace[1pt]
        Maintenance events with attributed downtime & $N^{\mathrm{A}}$ & 2,951 & events \\
        Attributed maintenance-event rate & $\lambda^{\mathrm{A}}$ & 1.151 & events/turbine-year \\
        Maintenance-event attribution coverage & $C^{\mathrm{A}}$ & 28.2 & \% \\
        \midrule
        \multicolumn{4}{@{}l@{}}{\underline{\strut\textit{Associated operational episodes}}} \\
        \addlinespace[1pt]
        Unique associated operational episodes & $M^{\mathrm{A}}$ & 2,890 & episodes \\
        Associated operational-episode rate & $\nu^{\mathrm{A}}$ & 1.127 & episodes/turbine-year \\
        \midrule
        \multicolumn{4}{@{}l@{}}{\underline{\strut\textit{Conditional duration and annual consequence}}} \\
        \addlinespace[1pt]
        Mean attributed downtime per attributed maintenance event & $\overline{H}_{\mathrm{ev}}^{\mathrm{A}}$ & 5.467 & h/attributed event \\
        Mean attributed downtime per associated episode & $\overline{H}_{\mathrm{ep}}^{\mathrm{A}}$ & 5.582 & h/episode \\
        Annual attributed downtime & $H_{\mathrm{ann}}^{\mathrm{A}}$ & 6.294 & h/turbine-year \\
        \bottomrule
    \end{tabularx}

    \vspace{2pt}
    \begin{minipage}{\linewidth}
        \footnotesize
        \textit{Note:} Conditional means reflect 16,132.50~h of SCADA-observed attributed non-generation rather than active repair time. WTG: wind turbine generator; CMMS: computerised maintenance management system; SCADA: supervisory control and data acquisition.
    \end{minipage}
\end{table}

\begin{figure}[!htbp]
    \centering
    \includegraphics[width=0.90\linewidth, trim=15pt 9pt 12pt 5pt, clip]{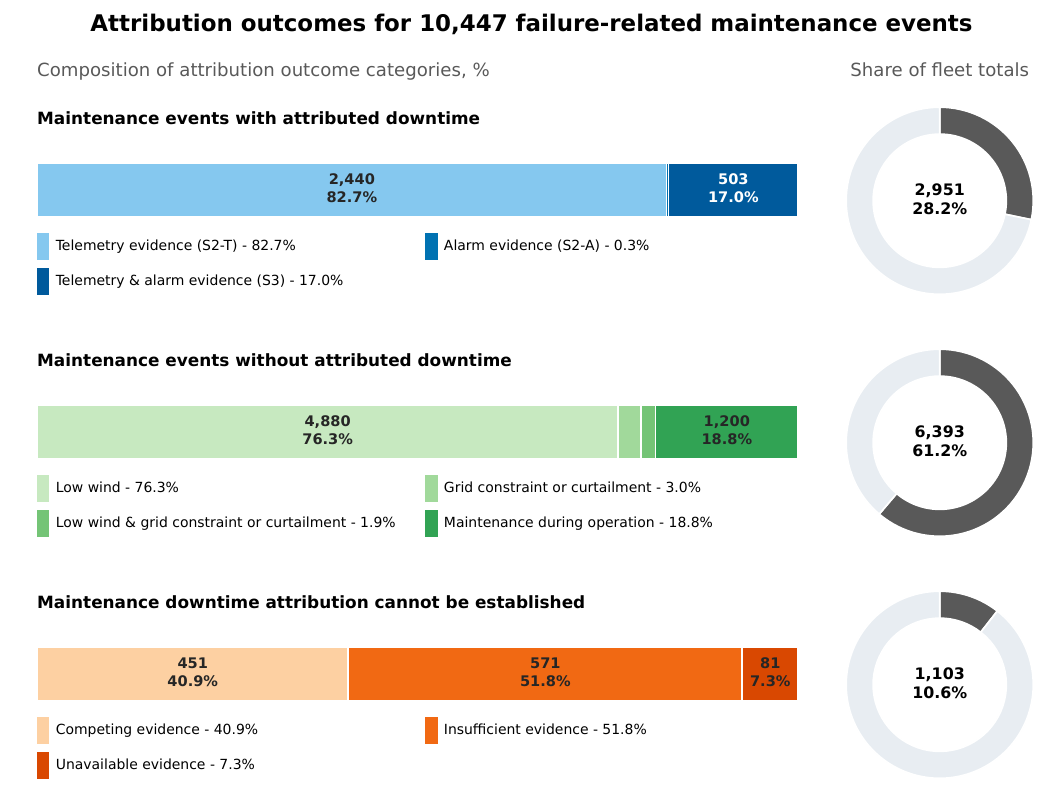}
    \caption[Attribution outcomes for the complete maintenance-event population]{Mutually exclusive attribution outcomes across all 10,447~eligible WTG events: within-group composition bars (subdivided by source support from Table~\ref{tab:ch5_source_support_classes} for attributed events) and fleet-share rings. WTG: wind turbine generator.}
    \label{fig:attribution_outcomes}
\end{figure}

Figure~\ref{fig:attribution_outcomes} partitions all 10,447~events into 2,951~attributed (28.2\%), 6,393~non-attributed (61.2\%), and 1,103~unresolved (10.6\%) outcomes. Under external-cause precedence, \emph{Low wind} dominates the non-attributed outcomes (4,880; 76.3\%). Of the 1,281~unlinked events passed to local operating-state resolution (item~5 in Subsection~\ref{subsec:association_attribution}), 1,200 fall in the \emph{Maintenance during operation} bar, which holds 18.8\% of non-attributed outcomes (1,108~operating-state matches and 92~\emph{No detected downtime}). \emph{Grid constraint or curtailment} (194; 3.0\%) and combined \emph{Low wind \& Grid constraint or curtailment} (119; 1.9\%) follow. Unresolved events comprise 571~\emph{Insufficient evidence} (51.8\%), 451~\emph{Competing evidence} (40.9\%), and 81~\emph{Unavailable evidence} (7.3\%). The \emph{Insufficient evidence} group combines 49~seven-criterion ties, none broken at priorities~6 or~7 after tying on priority~5, with 522~duration, censoring, or conflict failures.

\begin{figure}[!htbp]
    \centering
    \includegraphics[width=\linewidth, trim=8pt 19pt 6pt 3pt, clip]{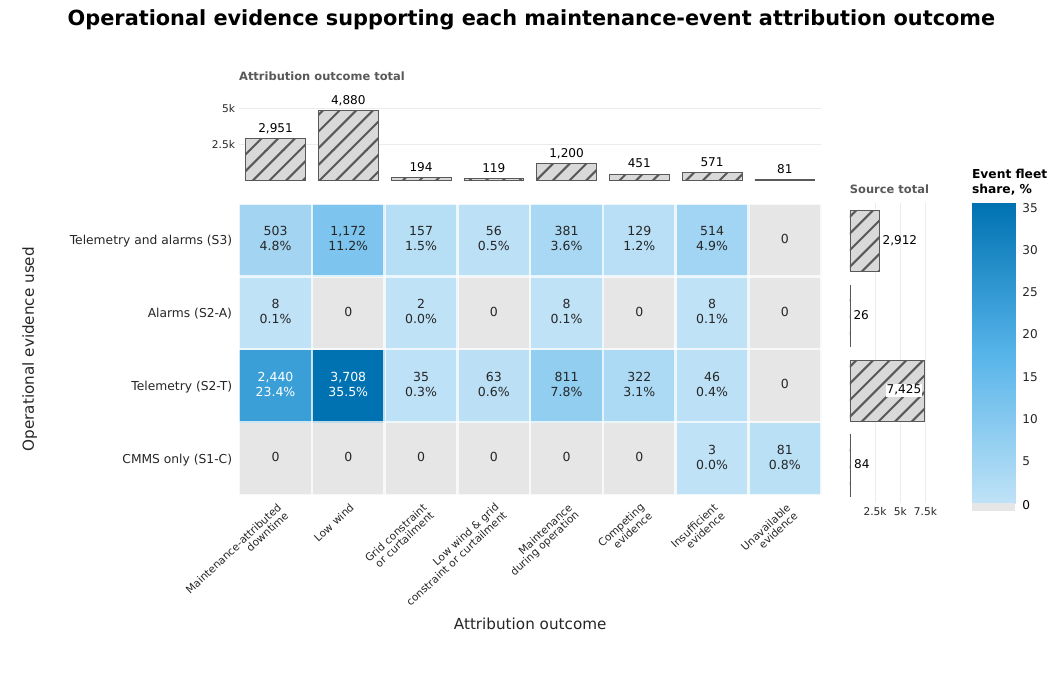}
    \caption[Operational evidence supporting maintenance-event attribution outcomes]{Source-support classes (Table~\ref{tab:ch5_source_support_classes}) versus attribution outcomes across all 10,447~eligible WTG events (counts, fleet shares, and marginal totals; groupings follow Figure~\ref{fig:attribution_outcomes}). CMMS: computerised maintenance management system; WTG: wind turbine generator.}
    \label{fig:attribution_evidence}
\end{figure}

Cross-tabulated against source support (Figure~\ref{fig:attribution_evidence}), outcomes show that telemetry-only (\texttt{S2-T}) support covers 7,425~events (71.1\%), dual-stream (\texttt{S3}) support 2,912 (27.9\%), CMMS-only (\texttt{S1-C}) support 84 (0.8\%), and alarm-only (\texttt{S2-A}) support 26 (0.2\%). Because usable telemetry takes precedence, \texttt{S2-A} remains small. The 2021 start of the alarm-and-status archive instead shapes the \texttt{S2-T}/\texttt{S3} split: \emph{Low wind} is predominantly \texttt{S2-T} (3,708 versus 1,172~\texttt{S3}), whereas \emph{Grid constraint or curtailment} relies chiefly on \texttt{S3} (157 versus 35~\texttt{S2-T} and 2~\texttt{S2-A}). Dual-stream \texttt{S3} support underlies 514 of 571~\emph{Insufficient evidence} events (4.9\% of the fleet cohort), so concurrent coverage does not ensure association, complete-duration, censoring, or compatibility compliance. The 84~\texttt{S1-C} cases (all 81~\emph{Unavailable evidence} plus three \emph{Insufficient evidence}) reflect unresolvable rather than necessarily absent operational data.

\subsection{System-group and maintenance-action reliability profiles}
\label{subsec:system_action_profiles}

\begin{figure}[!htbp]
    \centering
    \includegraphics[width=\linewidth]{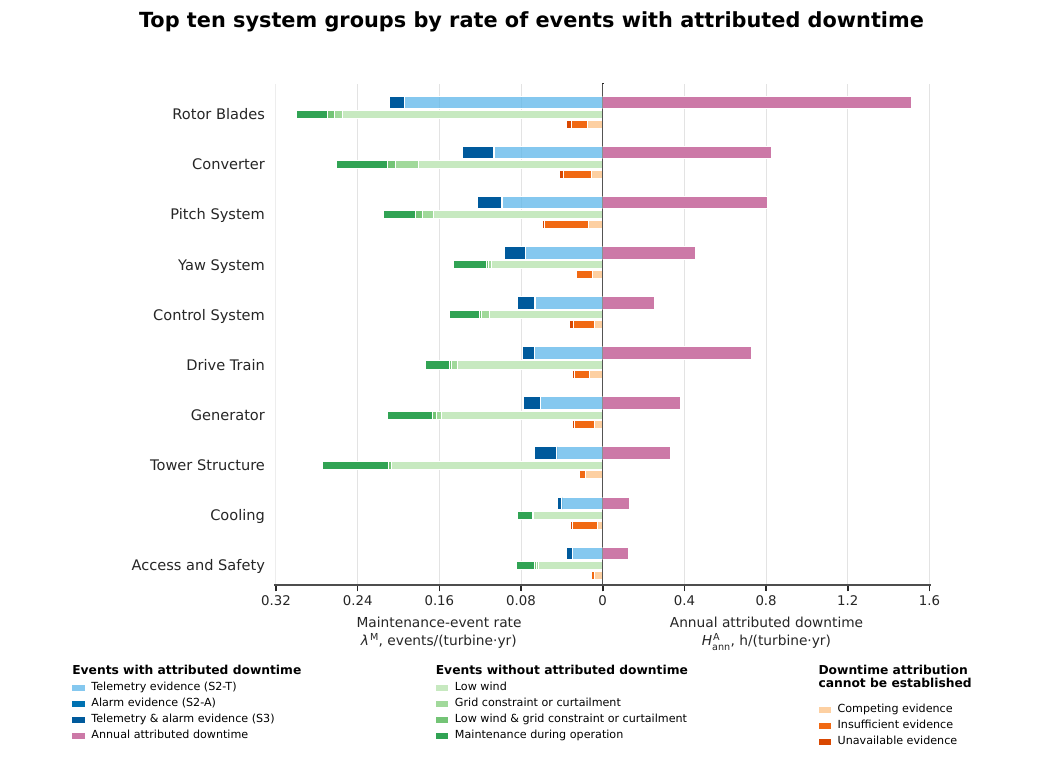}
    \caption[Outcome-resolved reliability profiles by system group]{Ten leading modified RDS-PP system groups ranked by attributed-event rate $\lambda^{\mathrm{A}}$ (10,447~WTG events; 2,563.3~turbine-years). Left: attributed (top bar, $\lambda^{\mathrm{A}}$), non-attributed, and unresolved sub-rates summing to $\lambda^{\mathrm{M}}$ (events/turbine-year). Right: episode-de-duplicated $H_{\mathrm{ann}}^{\mathrm{A}}$ (h/turbine-year). RDS-PP: Reference Designation System for Power Plants; WTG: wind turbine generator.}
    \label{fig:reliability_by_system_group}
\end{figure}

\begin{figure}[!htbp]
    \centering
    \includegraphics[width=\linewidth]{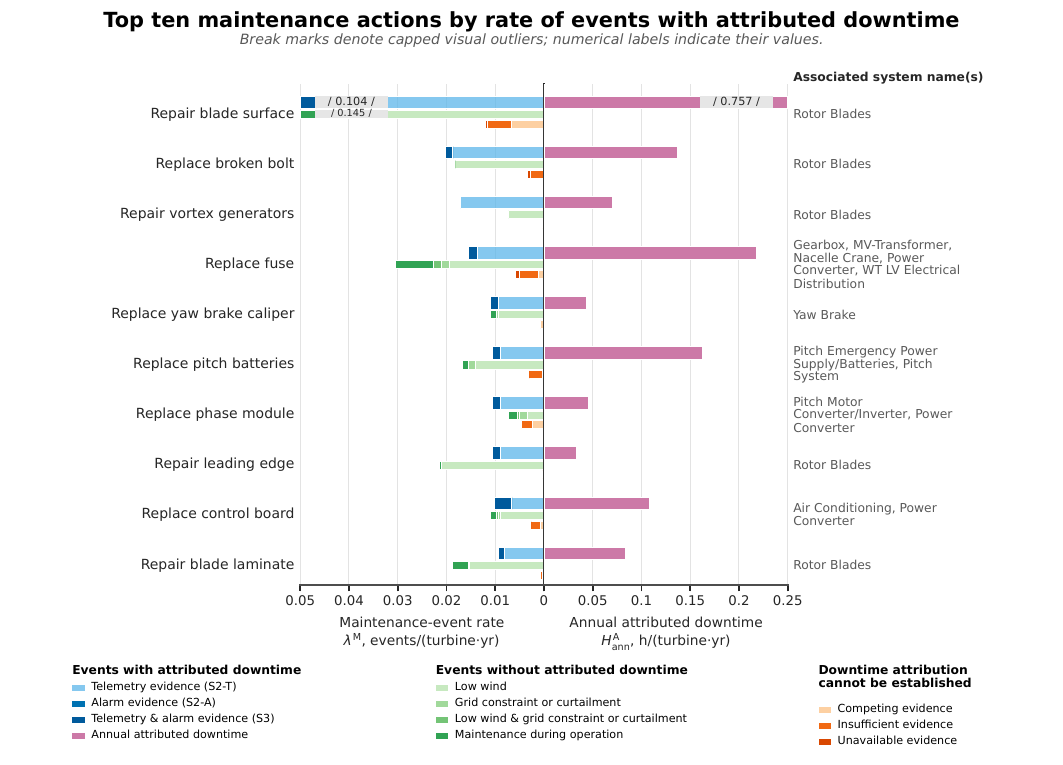}
    \caption[Outcome-resolved reliability profiles by system-aware maintenance action]{Ten leading specific maintenance actions ranked by $\lambda^{\mathrm{A}}$ (10,447~WTG events; 2,563.3~turbine-years), with Tier-1 RDS-PP systems at right (layout as in Figure~\ref{fig:reliability_by_system_group}; break marks indicate capped bars with uncapped value labels). WTG: wind turbine generator; RDS-PP: Reference Designation System for Power Plants; MV: medium voltage; WT LV: wind turbine low voltage.}
    \label{fig:reliability_by_action}
\end{figure}

Figures~\ref{fig:reliability_by_system_group} to~\ref{fig:reliability_by_failure_mode} plot mirrored profiles of the ten leading system groups, specific actions, and failure modes, ranked by unrounded $\lambda^{\mathrm{A}}$ (ties broken by $H_{\mathrm{ann}}^{\mathrm{A}}$ and stratum key). In each row, three left-hand bars decompose $\lambda^{\mathrm{M}}$ into attributed ($\lambda^{\mathrm{A}}$, top blue bar), non-attributed, and unresolved sub-rates. Right-hand bars show within-stratum de-duplicated $H_{\mathrm{ann}}^{\mathrm{A}}$.

In Figure~\ref{fig:reliability_by_system_group} (full-fleet exposure), \emph{Rotor Blades} leads both rate and downtime (535~attributed events; $\lambda^{\mathrm{A}} = 0.209$~events per turbine-year; $H_{\mathrm{ann}}^{\mathrm{A}} = 1.512$~h per turbine-year). \emph{Converter} (0.138; 0.825) and \emph{Pitch System} (0.123; 0.807) follow, the latter elevated once its records are separated from legacy blade and hydraulic codes. Below third place, the rankings diverge. \emph{Drive Train} ranks sixth by rate ($\lambda^{\mathrm{A}} = 0.079$) yet fourth by downtime (0.726~h per turbine-year), whereas \emph{Control System} ranks fifth by rate (0.083) at just 0.254~h per turbine-year. \emph{Tower Structure} shows heavy non-attributed workload relative to attributed unavailability.

Grouping actions by their normalised initial active verb (without lemmatisation to dictionary roots) concentrates 78.0\% of attributed events in \emph{Replace} (1,664~events; $\lambda^{\mathrm{A}} = 0.649$; $H_{\mathrm{ann}}^{\mathrm{A}} = 3.614$~h per turbine-year) and \emph{Repair} (637; 0.249; 1.664). The remaining verbs span $\lambda^{\mathrm{A}} = 0.043$ (\emph{Inspect}) to 0.007 (\emph{Remove}). Rate and downtime orderings invert between \emph{Clean} and \emph{Reset} (0.104 versus 0.127~h per turbine-year) and at tenth-ranked \emph{Remove} (0.124).

At the specific-action level (Figure~\ref{fig:reliability_by_action}, where associated systems are listed without rate partitioning), \emph{Repair blade structural and surface damage} (\emph{Repair blade surface}) leads with 267~attributed events ($\lambda^{\mathrm{A}} = 0.104$; $H_{\mathrm{ann}}^{\mathrm{A}} = 0.757$~h per turbine-year). \emph{Replace broken bolt} (52; 0.020) and \emph{Repair vortex generators} (44; 0.017; small aerodynamic blade fins) follow, and five of the ten leaders involve \emph{Rotor Blades} (operational context in Subsection~\ref{subsec:engineering_literature}). \emph{Replace fuse} ranks fourth by rate (40~events; $\lambda^{\mathrm{A}} = 0.016$) yet second in displayed downtime (0.218~h per turbine-year). This action pools protective-device trips across gearbox, medium-voltage transformer, crane, converter, and low-voltage circuits rather than a single fault cause.

\subsection{Failure-mode reliability profiles by attributed-event rate}
\label{subsec:failure_mode_rate_profiles}

\begin{figure}[!htbp]
    \centering
    \includegraphics[width=\linewidth]{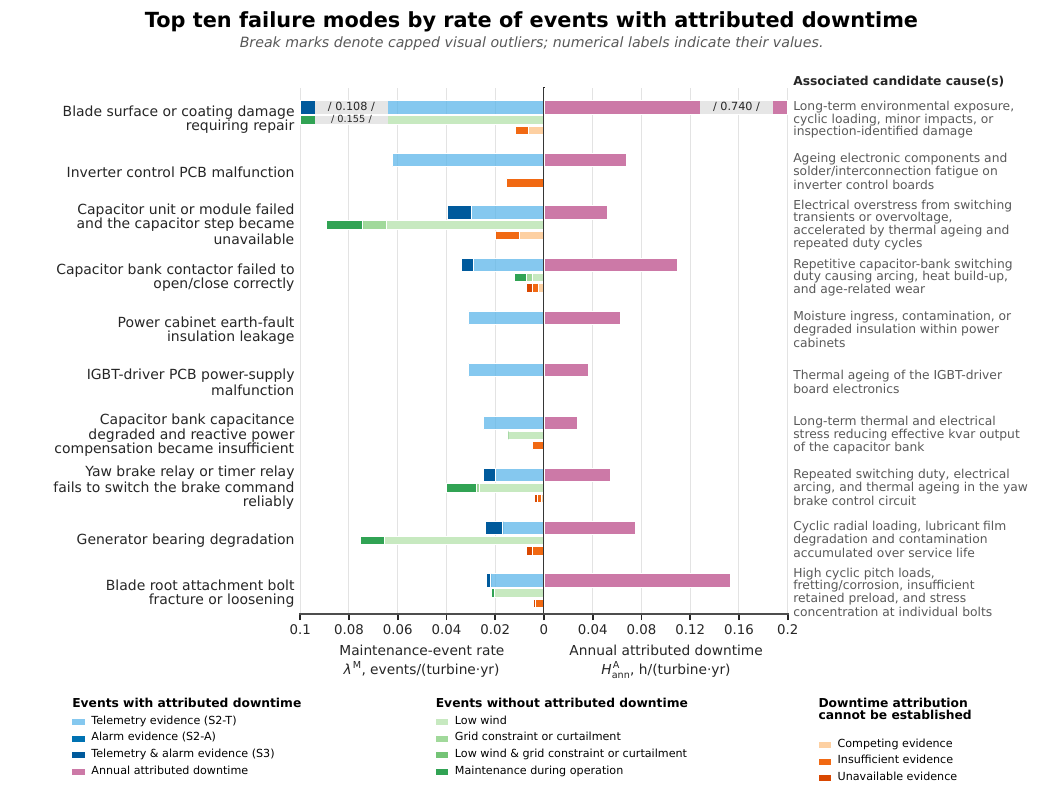}
    \caption[Outcome-resolved reliability profiles by failure mode]{Ten leading failure-mode contexts ranked by $\lambda^{\mathrm{A}}$ on registered applicable exposure (10,447~WTG events; layout as in Figure~\ref{fig:reliability_by_system_group}, with applicable turbine-years abbreviated as turbine-years on axes). Applicable cohorts: 280~WTGs (Rows~1 and~10), 115 (Row~8), 45 (Rows~4 and~9), 22 (Rows~3 and~7), and 7 (Rows~2, 5, and~6); Row~5 is a flagged context. WTG: wind turbine generator; PCB: printed circuit board; IGBT: insulated-gate bipolar transistor; kvar: kilovolt-ampere reactive.}
    \label{fig:reliability_by_failure_mode}
\end{figure}

Figure~\ref{fig:reliability_by_failure_mode} resolves the 10,447-event cohort to unpooled failure-mode contexts ranked by $\lambda^{\mathrm{A}}$ on registered applicable exposure ($J_f = 7$ to 280~turbines), with candidate causes at right.

On full-fleet exposure, \emph{Blade surface or coating damage requiring repair} (Row~1) leads both rate and displayed burden. Its 276~attributed events, out of 704~eligible ($\lambda^{\mathrm{A}} = 0.108$; $C^{\mathrm{A}} = 39.2\%$), link to 262~episodes ($\overline{H}_{\mathrm{ep}}^{\mathrm{A}} = 7.240$~h; $H_{\mathrm{ann}}^{\mathrm{A}} = 0.740$~h per turbine-year). Seven-turbine cohorts (64.1~turbine-years), by contrast, elevate brief electronic modes from minimal counts. \emph{Inverter control PCB malfunction} (Row~2; PCB denotes printed circuit board) ranks second ($\lambda^{\mathrm{A}} = 0.062$; 4/5~events; $C^{\mathrm{A}} = 80.0\%$; $\overline{H}_{\mathrm{ep}}^{\mathrm{A}} = 1.083$~h; $H_{\mathrm{ann}}^{\mathrm{A}} = 0.068$). Flagged Row~5 (\emph{Power cabinet earth-fault insulation leakage}) and retained Row~6 (\emph{IGBT-driver PCB power-supply malfunction}, where IGBT denotes insulated-gate bipolar transistor) each reach $\lambda^{\mathrm{A}} = 0.031$ and 100.0\% coverage from two events ($\overline{H}_{\mathrm{ep}}^{\mathrm{A}} = 2.000$ and 1.167~h). These ranks reflect concentrated cohort activity rather than fleet workload.

Mode-level resolution also separates three capacitor pathways: contactor switching failure (Row~4; 45~turbines, 412.2~turbine-years; $\overline{H}_{\mathrm{ep}}^{\mathrm{A}} = 3.226$~h; $H_{\mathrm{ann}}^{\mathrm{A}} = 0.110$), step unavailability (Row~3; 22~turbines, 201.5~turbine-years; $\overline{H}_{\mathrm{ep}}^{\mathrm{A}} = 1.312$~h), and capacitance degradation (Row~7; 22~turbines; $\overline{H}_{\mathrm{ep}}^{\mathrm{A}} = 1.100$~h). It likewise isolates yaw-brake relay faults (Row~8; 115~turbines, 1,051.8~turbine-years; $C^{\mathrm{A}} = 36.1\%$) and generator bearing degradation (Row~9; 45~turbines; $C^{\mathrm{A}} = 22.7\%$). Rate ordering, however, misses high-consequence stoppages. \emph{Blade root attachment bolt fracture or loosening} (Row~10; 280~turbines; 61/127~events; 55~episodes) ranks tenth by rate ($\lambda^{\mathrm{A}} = 0.024$) yet second in displayed burden (0.153~h per turbine-year; $\overline{H}_{\mathrm{ep}}^{\mathrm{A}} = 7.121$~h). Prolonged mechanical or major-exchange stoppages are absent from the rate-ranked top ten altogether, which motivates burden-ranked FMEA on the retained cohort.

\subsection{Burden-based FMEA prioritisation and parent-system context}
\label{subsec:fmea_burden_prioritisation}

Table~\ref{tab:ch6_rpn_audit_reconciliation} reconciles all 1,260~contexts across the five evidence statuses. Of the 1,047~retained contexts (8,933~events), 619 enter primary ranking and 365 carry resolved-zero primary burden (363 with $N_f^{\mathrm{A}} = 0$ and two alarm-only contexts with $H_f^{\mathrm{A}} = 0$); the remaining 63 are wholly unresolved. The 213~flagged contexts (1,514~events) partition separately and include one topology-contradicted context. Across the 19~WTG system groups, retained contexts average 55.1 per group (median 42; range 14 to 177). Event counts are sparse: the overall median is two events per context, with 388~single-event contexts, and the ranked-mode median is six, with 106~single-event modes. Ranked burdens $B_f^{\mathrm{obs}}$ span more than three orders of magnitude, from 0.00020 to 0.7401~h per applicable turbine-year (median 0.00306; mean 0.01302, or 4.26~times the median).

\begin{table}[!htbp]
    \centering
    \footnotesize
    \setlength{\tabcolsep}{6pt}
    \renewcommand{\arraystretch}{1.12}
    \caption[Failure-mode contexts by review and evidence status]{Reconciliation of all 1,260~evaluated failure-mode contexts (10,447~WTG events) across retained (8,933~events) and quarantined flagged (1,514~events) cohorts.}
    \label{tab:ch6_rpn_audit_reconciliation}
    \begin{tabularx}{\linewidth}{@{} >{\RaggedRight\arraybackslash}X >{\RaggedRight\arraybackslash}p{2.7cm} >{\raggedleft\arraybackslash}p{1.6cm} >{\raggedleft\arraybackslash}p{1.6cm} >{\RaggedRight\arraybackslash}X @{}}
        \toprule
        \textbf{Evidence status} & \textbf{Condition} & \multicolumn{1}{l}{\makecell[bl]{\textbf{Retained}\\\textbf{contexts}}} & \multicolumn{1}{l}{\makecell[bl]{\textbf{Flagged}\\\textbf{contexts}}} & \textbf{Treatment} \\
        \midrule
        Positive burden on valid applicable exposure & $E_f>0$, $H_f^{\mathrm{A}}>0$ & 619 & 117 & Primary burden rank; flagged diagnostic rank kept separate \\
        \lighttablerule
        Resolved outcome, no attributed event & $N_f^{\mathrm{R}}>0$, $N_f^{\mathrm{A}}=0$ & 363 & 74 & Zero burden; unranked \\
        \lighttablerule
        Attributed event, zero primary SCADA hours & $N_f^{\mathrm{A}}>0$, $H_f^{\mathrm{A}}=0$ & 2 & 0 & Zero burden; unranked \\
        \lighttablerule
        All outcomes unresolved & $N_f^{\mathrm{R}}=0$ & 63 & 21 & No burden value or rank \\
        \lighttablerule
        Undefined applicable exposure & Applicable exposure unresolved or invalid & 0 & 1 & Conditional rates, burden, and ranks withheld \\
        \midrule
        \textbf{Total evaluated contexts} &  & \textbf{1,047} & \textbf{213} &  \\
        \bottomrule
    \end{tabularx}

    \vspace{2pt}
    \begin{minipage}{\linewidth}
        \footnotesize
        \textit{Note:} $E_f$: registered applicable exposure (turbine-years); $H_f^{\mathrm{A}}$: SCADA-observed attributed hours; $N_f^{\mathrm{A}}$, $N_f^{\mathrm{R}}$: attributed and resolved events. WTG: wind turbine generator; SCADA: supervisory control and data acquisition.
    \end{minipage}
\end{table}

\begin{figure}[!htbp]
    \centering
    \includegraphics[width=0.9\linewidth]{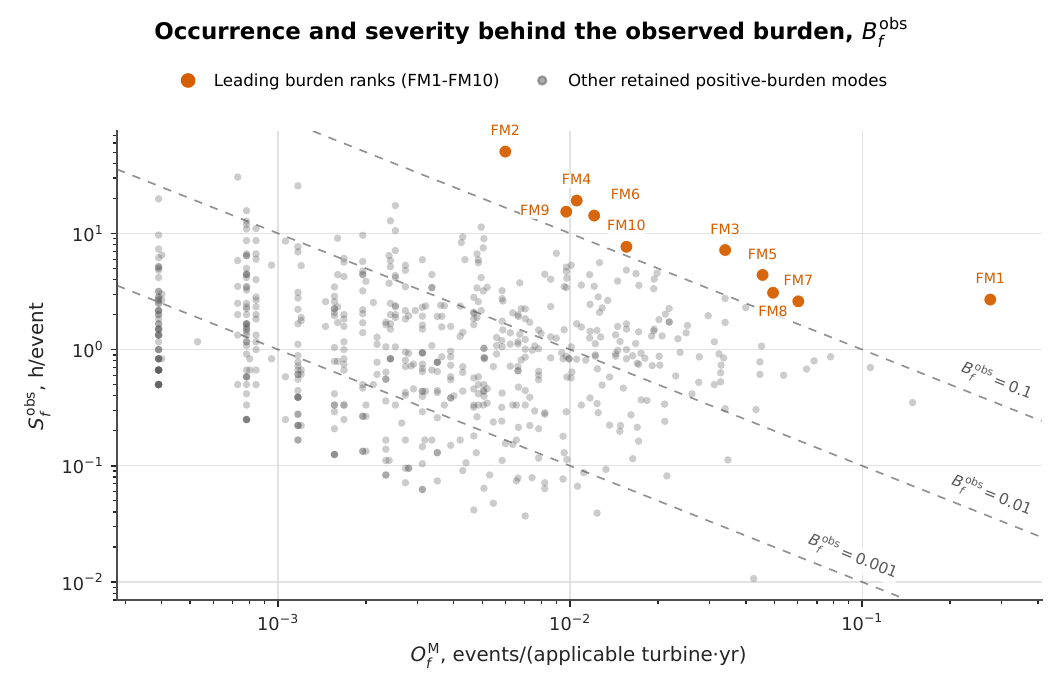}
    \caption[Occurrence and severity behind leading burdens]{Empirical occurrence $O_f^{\mathrm{M}}$ versus observed severity $S_f^{\mathrm{obs}}$ across all 619~retained positive-burden modes on logarithmic axes, highlighting \texttt{FM1} to \texttt{FM10}; darker grey markers reflect overplotting and dashed diagonals mark constant $B_f^{\mathrm{obs}}$ (h/applicable turbine-year). \texttt{FM}: retained primary-burden failure-mode rank.}
    \label{fig:occurrence_severity}
\end{figure}

Figure~\ref{fig:occurrence_severity} plots all 619~ranked modes on the log-log $(O_f^{\mathrm{M}}, S_f^{\mathrm{obs}})$ plane, with iso-burden diagonals marking constant $O_f^{\mathrm{M}} S_f^{\mathrm{obs}}$. The left-hand vertical bands reflect integer event counts scaled by $E_f$ and should be read alongside $J_f$ and $N_f^{\mathrm{M}}$. Table~\ref{tab:ch6_primary_rpn_ranking} details the top ten retained profiles (\texttt{FM1} to \texttt{FM10}).

\begin{sidewaystable}[!p]
    \centering
    \scriptsize
    \setlength{\tabcolsep}{2.5pt}
    \renewcommand{\arraystretch}{1.08}
    \caption[Leading retained failure modes by observed annual burden]{Ten leading retained failure-mode profiles ranked by observed annual burden $B_f^{\mathrm{obs}}$ on registered applicable exposure.}
    \label{tab:ch6_primary_rpn_ranking}
    \begin{tabularx}{\linewidth}{@{} l >{\RaggedRight\arraybackslash}p{1.35cm} >{\RaggedRight\arraybackslash}X >{\RaggedRight\arraybackslash}X >{\RaggedRight\arraybackslash}X >{\RaggedRight\arraybackslash}X r r r r r @{}}
        \toprule
        \textbf{Mode} & \textbf{System} & \textbf{Failure mode} & \textbf{Candidate causes} & \textbf{Common mechanisms} & \textbf{Possible symptoms} & $J_f$ & $N_f^{\mathrm{M}}$/$N_f^{\mathrm{A}}$ & $O_f^{\mathrm{M}}$ & $S_f^{\mathrm{obs}}$ & $B_f^{\mathrm{obs}}$ \\
        \midrule
        \texttt{FM1} & Rotor Blades & Blade surface or coating damage requiring repair & Long-term environmental exposure, cyclic loading, minor impacts, or inspection-identified damage & Surface coating breakdown, laminate wear or local delamination of the composite blade surface & Category 3/4 damage reports, visible blade defects during inspections, and general blade repair campaigns & 280 & 704/276 & 0.2746 & 2.69 & 0.7401 \\
        \lighttablerule
        \texttt{FM2} & Drive Train & HSS or third-stage gear/shaft damage & High cyclic torque, misalignment, and progressive tooth distress in the high-speed stage & High-speed-stage tooth-contact fatigue, bending fracture, or shaft damage & HSS gear or pinion CMS alarms, broken teeth, HSS repair, shaft replacement, or stage-focused inspection & 273 & 15/5 & 0.0060 & 50.59 & 0.3036 \\
        \lighttablerule
        \texttt{FM3} & Generator & Generator internal electrical failure requiring full generator replacement & Cumulative thermal cycling, insulation ageing, moisture/contamination ingress, and sustained electrical stress & Severe internal electrical degradation of generator active parts makes the unit non-repairable on site & Repeated generator-related trips or abnormal measurements followed by full generator replacement & 45 & 14/9 & 0.0340 & 7.19 & 0.2442 \\
        \lighttablerule
        \texttt{FM4} & Rotor Blades & Severe blade structural failure requiring ground repair or full blade replacement & Severe lightning, extensive cracking/delamination, failed previous repair, or catastrophic local damage & Major composite damage exceeds safe up-tower repair capability & Category 5 findings, blade removal to ground, extended outage, ground repair, or complete blade replacement & 280 & 27/13 & 0.0105 & 19.16 & 0.2018 \\
        \lighttablerule
        \texttt{FM5} & Converter & Main inverter stator/line/control contactor or relay fails & Electrical arcing, thermal ageing, loose neutral/auxiliary wiring, and high switching duty & Contact welding, coil burnout, auxiliary feedback loss, or relay dropout in \texttt{MI} switching circuits & Controller fault-code trips (\texttt{FM300}/\texttt{FM1201}/\texttt{FM1208}/\texttt{FM1209}), no-ready states, or repeated contactor/relay replacement & 206 & 86/27 & 0.0456 & 4.39 & 0.2001 \\
        \lighttablerule
        \texttt{FM6} & Yaw System & Yaw gearbox housing cracked or broken & High cyclic torsional loading, shock loading during yawing, and stress concentration at the gearbox support structure & Structural cracking and fracture of the gearbox housing/drive unit, often accompanied by oil loss and loss of one or both yaw drives & Broken yaw box, oil staining on tower/nacelle area, turbine operated in manual yaw or stopped with fault codes \texttt{FM400}/\texttt{FM411} until gearbox replacement & 280 & 31/17 & 0.0121 & 14.23 & 0.1721 \\
        \lighttablerule
        \texttt{FM7} & Converter & Converter control, distribution, or driver PCB fails & Thermal ageing, overvoltage stress, contamination, and collateral damage from upstream power faults & Electronic component burnout, logic failure, or signal routing loss on control and thread boards & Class A/B/C faults, thread shutdowns, control loss, or replacement of \texttt{TDB}/\allowbreak\texttt{AEAB}/\allowbreak\texttt{AEBI}/\allowbreak\texttt{AEPS}/\allowbreak\texttt{AEDB}/\allowbreak\texttt{DB}/\allowbreak\texttt{CCB}-class boards & 206 & 114/35 & 0.0605 & 2.60 & 0.1573 \\
        \lighttablerule
        \texttt{FM8} & Rotor Blades & Blade root attachment bolt fracture or loosening & High cyclic pitch loads, fretting/corrosion, insufficient retained preload, and stress concentration at individual bolts & Fatigue fracture, preload loss, and load redistribution in the blade-to-hub fastener set & Broken bolts/screws at the blade root, pitch-related alarms, extraction of failed bolts, and replacement of adjacent bolts or full retrofit sets & 280 & 127/61 & 0.0495 & 3.08 & 0.1528 \\
        \lighttablerule
        \texttt{FM9} & Generator & Generator rotor cable fault & Flex-fatigue, rubbing, vibration, and electrical ageing of moving cable circuits & Insulation breakdown, conductor damage, or intermittent short/open in rotor cables disrupts current transfer & High rotor/grid current alarms, \texttt{MT} cell trips, troubleshooting, and rotor cable replacement & 45 & 4/2 & 0.0097 & 15.38 & 0.1492 \\
        \lighttablerule
        \texttt{FM10} & Generator & Fastener failure in the axle pin-stator star bolted joint & Cyclic vibration loading and loss of clamp force at the joint & Fatigue cracking or thread damage in the bolted connection & Defective bolt detected during maintenance & 7 & 1/1 & 0.0156 & 7.67 & 0.1196 \\
        \bottomrule
    \end{tabularx}

    \vspace{2pt}
    \begin{minipage}{\linewidth}
        \scriptsize
        \textit{Note:} $J_f$: applicable turbines; $N_f^{\mathrm{M}}$/$N_f^{\mathrm{A}}$: eligible/attributed events; $O_f^{\mathrm{M}}$: events/applicable turbine-year; $S_f^{\mathrm{obs}}$: h/eligible event; $B_f^{\mathrm{obs}}$: h/applicable turbine-year (from unrounded $O_f^{\mathrm{M}} S_f^{\mathrm{obs}}$). First-column \texttt{FM} tags denote default primary burden ranks; in-cell monospaced codes (\texttt{FM300} to \texttt{FM1209}, \texttt{MI}, \texttt{MT}, \texttt{TDB} to \texttt{CCB}) are fault, circuit, or board identifiers retained from the source maintenance-record text and are unrelated to the rank tags. Applicable exposures (turbine-years): \texttt{FM1}, \texttt{FM4}, \texttt{FM6}, \texttt{FM8} (2,563.3); \texttt{FM2} (2,499.2); \texttt{FM3}, \texttt{FM9} (412.2); \texttt{FM5}, \texttt{FM7} (1,885.4); \texttt{FM10} (64.1). Blade categories lack documented grading rules; active parts denote electromagnetic windings and cores, threads parallel converter branches, and up-tower repair in-situ turbine work. HSS: high-speed shaft; CMS: condition monitoring system; PCB: printed circuit board.
    \end{minipage}
\end{sidewaystable}

Decomposing $B_f^{\mathrm{obs}}$ separates three archetypes and an intermediate band (Table~\ref{tab:ch6_primary_rpn_ranking}). First, \texttt{FM1} (\emph{Blade surface or coating damage requiring repair}) reflects frequent moderate-duration work (704~events; $S_f^{\mathrm{obs}} = 2.69$~h; $B_f^{\mathrm{obs}} = 0.7401$, or 2.44~times \texttt{FM2}). Second, rare prolonged mechanical and structural stoppages form the upper-left frontier of Figure~\ref{fig:occurrence_severity}. They are led by \texttt{FM2} (\emph{HSS or third-stage gear/shaft damage}, where HSS denotes high-speed shaft; 15~events across 273~geared turbines; $S_f^{\mathrm{obs}} = 50.59$~h from five attributed outages averaging $\approx 152$~h; $B_f^{\mathrm{obs}} = 0.3036$), followed by severe blade structural failure (\texttt{FM4}; 19.16~h, 0.2018) and cracked yaw-gearbox housings (\texttt{FM6}; 14.23~h, 0.1721). Third, small-cohort \emph{Generator} modes carry high cohort-specific burdens: full replacement (\texttt{FM3}; 14~events in 45~turbines, 0.2442), rotor cable faults (\texttt{FM9}; 4 in 45, 0.1492), and axle pin-stator joint fastener failure (\texttt{FM10}; 1 in 7, 0.1196, a single 7.67~h service outage). Converter switching and board modes (\texttt{FM5}, \texttt{FM7}; 206~turbines) and blade-root fastener failures (\texttt{FM8}; 280~turbines) form the intermediate band.

Only \texttt{FM1} and \texttt{FM8} appear in the all-eligible rate-ordered top ten (Figure~\ref{fig:reliability_by_failure_mode}, which includes flagged Row~5). That ranking instead elevates brief small-cohort electronic and capacitor modes and omits \texttt{FM2} to \texttt{FM7}, \texttt{FM9}, and \texttt{FM10}.

Table~\ref{tab:ch6_system_group_context} pairs leading retained modes with independent parent-system burdens $B_g^{\mathrm{obs}}$ (\texttt{SR1} to \texttt{SR10}). Relative to Figure~\ref{fig:reliability_by_system_group}, quarantine lowers two systems. Quarantining flagged fuse openings (\texttt{FLAG3}) lowers \emph{Converter} from 0.825 to 0.5624~h per fleet turbine-year, and quarantining mixed-wording battery and suspected brake profiles (\texttt{FLAG1}, \texttt{FLAG5}) lowers \emph{Pitch System} from 0.807 to 0.5146. \emph{Drive Train} changes less (0.726 to 0.6895) and therefore rises from fourth to second (\texttt{SR2}), behind \emph{Rotor Blades} (\texttt{SR1}; 1.4695). \emph{Generator}, by contrast, ranks sixth fleet-wide (\texttt{SR6}; 0.3138) despite hosting \texttt{FM3}, \texttt{FM9}, and \texttt{FM10}. Pairing conditional mode and parent-system tables thus separates cohort-specific priorities from portfolio unavailability drivers.

\begin{table}[!htbp]
    \centering
    \footnotesize
    \setlength{\tabcolsep}{5pt}
    \renewcommand{\arraystretch}{1.08}
    \newcommand{\modeEntry}[2]{%
        \ifhmode\par\fi
        \settowidth{\hangindent}{\texttt{#1}:~}%
        \hangafter=1\noindent\texttt{#1}:~#2%
    }
    \caption[Leading systems and their retained failure modes]{Ten leading parent systems ordered by retained-event fleet burden $B_g^{\mathrm{obs}}$ (2,563.3~turbine-years), with each system's top three retained modes (parenthesised $B_f^{\mathrm{obs}}$ on applicable exposure).}
    \label{tab:ch6_system_group_context}
    \begin{tabularx}{\linewidth}{@{} l >{\raggedright\arraybackslash\hyphenpenalty=10000\exhyphenpenalty=10000}p{2.7cm} r >{\RaggedRight\arraybackslash\scriptsize}X @{}}
        \toprule
        \textbf{Rank} & \textbf{Turbine system} & $B_g^{\mathrm{obs}}$ & \multicolumn{1}{l@{}}{\footnotesize\textbf{Leading modes and individual primary burdens}} \\
        \midrule
        \texttt{SR1} & Rotor Blades & 1.4695 & \modeEntry{FM1}{Blade surface or coating damage requiring repair (0.7401)} \modeEntry{FM4}{Severe blade structural failure requiring ground repair or full blade replacement (0.2018)} \modeEntry{FM8}{Blade root attachment bolt fracture or loosening (0.1528)} \\
        \lighttablerule
        \texttt{SR2} & Drive Train & 0.6895 & \modeEntry{FM2}{HSS or third-stage gear/shaft damage (0.3036)} \modeEntry{FM22}{High-speed shaft bearing damage (0.0614)} \modeEntry{FM39}{Gearbox internal damage requiring full replacement (0.0428)} \\
        \lighttablerule
        \texttt{SR3} & Converter & 0.5624 & \modeEntry{FM5}{Main inverter stator/line/control contactor or relay fails (0.2001)} \modeEntry{FM7}{Converter control, distribution, or driver PCB fails (0.1573)} \modeEntry{FM11}{Capacitor bank contactor failed to open/close correctly (0.1096)} \\
        \lighttablerule
        \texttt{SR4} & Pitch System & 0.5146 & \modeEntry{FM16}{Pitch brake assembly fails to release or hold correctly (0.0758)} \modeEntry{FM19}{Motor brake drags or fails to release/hold correctly (0.0706)} \modeEntry{FM21}{Pitch drive motor internal electrical or mechanical failure (0.0646)} \\
        \lighttablerule
        \texttt{SR5} & Yaw System & 0.4183 & \modeEntry{FM6}{Yaw gearbox housing cracked or broken (0.1721)} \modeEntry{FM13}{Hydraulic yaw brake caliper leaks oil (0.0918)} \modeEntry{FM28}{Yaw brake relay or timer relay fails to switch the brake command reliably (0.0547)} \\
        \lighttablerule
        \texttt{SR6} & Generator & 0.3138 & \modeEntry{FM3}{Generator internal electrical failure requiring full generator replacement (0.2442)} \modeEntry{FM9}{Generator rotor cable fault (0.1492)} \modeEntry{FM10}{Fastener failure in the axle pin-stator star bolted joint (0.1196)} \\
        \lighttablerule
        \texttt{SR7} & Control System & 0.2439 & \modeEntry{FM34}{Interbus node, I/O card or bus controller failed (0.0484)} \modeEntry{FM68}{Emergency circuit relay or emergency power element failed (0.0287)} \modeEntry{FM80}{Rotor speed monitoring chain failed (0.0244)} \\
        \lighttablerule
        \texttt{SR8} & Tower Structure & 0.2178 & \modeEntry{FM40}{Exterior tower oil contamination (0.0424)} \modeEntry{FM55}{Tower exterior surface corrosion (0.0348)} \modeEntry{FM59}{Emergency lantern unavailable or nonfunctional (0.0324)} \\
        \lighttablerule
        \texttt{SR9} & Non-Pitch Hydraulics & 0.1310 & \modeEntry{FM52}{Accumulator or nitrogen precharge deficiency (0.0354)} \modeEntry{FM89}{Electrical supply or switching fault in hydraulic power circuit (0.0202)} \modeEntry{FM101}{Hydraulic pump unable to deliver required flow or pressure (0.0173)} \\
        \lighttablerule
        \texttt{SR10} & Cooling & 0.1135 & \modeEntry{FM134}{Main inverter or converter cooling circuit leaks externally (0.0131)} \modeEntry{FM139}{AC unit loses cooling or stops operating (0.0128)} \modeEntry{FM148}{Nacelle or external cooler fan motor fails (0.0112)} \\
        \bottomrule
    \end{tabularx}

    \vspace{2pt}
    \begin{minipage}{\linewidth}
        \footnotesize
        \textit{Note:} $B_g^{\mathrm{obs}}$ (h/turbine-year) and $B_f^{\mathrm{obs}}$ (h/applicable turbine-year) are non-additive across strata. Interbus denotes a serial industrial fieldbus network. \texttt{SR}: system rank; \texttt{FM}: retained primary-burden failure-mode rank; HSS: high-speed shaft; PCB: printed circuit board; I/O: input/output; AC: air conditioning.
    \end{minipage}
\end{table}

\subsection{Sensitivity to episode reconstruction, matching tolerance, and exposure scope}
\label{subsec:sensitivity_results}

Across the four one-factor duration and matching scenarios on the 10,447-event fleet cohort (Table~\ref{tab:ch5_parameter_sensitivity}), annual attributed downtime spans 5.798 to 6.701~h per turbine-year ($-7.88\%$ to $+6.47\%$ around 6.294). Between 952 and 1,259~events change outcome per scenario, yet nine or ten of the reference top-ten systems persist, with \emph{Rotor Blades} first throughout.

\begin{table}[!htbp]
    \centering
    \caption[Sensitivity to episode duration and matching tolerance]{Fleet sensitivity of attribution counts, hours, and annual downtime across minimum-duration and matching-tolerance scenarios (10,447~WTG events; bold denotes reference).}
    \label{tab:ch5_parameter_sensitivity}
    \footnotesize
    \setlength{\tabcolsep}{4pt}
    \renewcommand{\arraystretch}{1.18}
    \begin{tabular*}{\linewidth}{@{\extracolsep{\fill}} c c c c c c c @{}}
        \toprule
        \makecell{\textbf{Minimum}\\\textbf{duration}\\\textbf{(min)}} & \makecell{\textbf{Matching}\\\textbf{tolerance}\\\textbf{(h)}} & \makecell{\textbf{Events /}\\\textbf{episodes}\\($N^{\mathrm{A}}$ / $M^{\mathrm{A}}$)} & \makecell{\textbf{Attributed}\\\textbf{hours}\\($H^{\mathrm{A}}$, h)} & \makecell{\textbf{Annual}\\\textbf{downtime}\\($H_{\mathrm{ann}}^{\mathrm{A}}$, h/turbine-year)} & \makecell{\textbf{Downtime}\\\textbf{change}\\\textbf{(\%)}} & \makecell{\textbf{Attribution}\\\textbf{gained /}\\\textbf{lost}} \\
        \midrule
        \textbf{30} & \textbf{24} & \textbf{2,951 / 2,890} & \textbf{16,132.50} & \textbf{6.294} & \textbf{Reference} & n.a. \\
        10 & 24 & 3,249 / 3,187 & 14,862.00 & 5.798 & $-7.88$ & 529 / 231 \\
        60 & 24 & 2,463 / 2,405 & 17,141.17 & 6.687 & $+6.25$ & 104 / 592 \\
        30 & 12 & 2,693 / 2,638 & 15,338.17 & 5.984 & $-4.92$ & 79 / 337 \\
        30 & 48 & 3,113 / 3,056 & 17,176.67 & 6.701 & $+6.47$ & 257 / 95 \\
        \bottomrule
    \end{tabular*}

    \vspace{2pt}
    \begin{minipage}{\linewidth}
        \footnotesize
        \textit{Note:} $N^{\mathrm{A}}$: attributed events; $M^{\mathrm{A}}$: unique episodes; $H^{\mathrm{A}}$: SCADA-observed attributed hours (over 2,563.3~turbine-years; fixed $\pm 24~\mathrm{h}$ evidence windows). Gained and lost counts track primary attribution membership rather than all outcome transitions. WTG: wind turbine generator; SCADA: supervisory control and data acquisition; n.a.: not applicable.
    \end{minipage}
\end{table}

Duration thresholds move counts and downtime in opposite directions. A 10~min floor raises $N^{\mathrm{A}}$ to 3,249 but lowers downtime by 7.88\% (5.798~h per turbine-year), because brief nearby stops displace longer outages under temporal precedence. A 60~min floor lowers $N^{\mathrm{A}}$ to 2,463 but raises downtime by 6.25\% (6.687), as work orders match longer surviving outages. This displacement supports the 30~min floor, which filters brief stops while duration stays out of the selection precedence, so matching never systematically picks the longest outage. Matching-tolerance shifts move counts and hours together ($-4.92\%$ at 12~h; $+6.47\%$ at 48~h). Reselection nevertheless induces two-way membership turnover through altered shared-episode conflicts (79~gained and 337~lost at 12~h; 257~gained and 95~lost at 48~h).

\begin{figure}[!htbp]
    \centering
    \includegraphics[width=\linewidth]{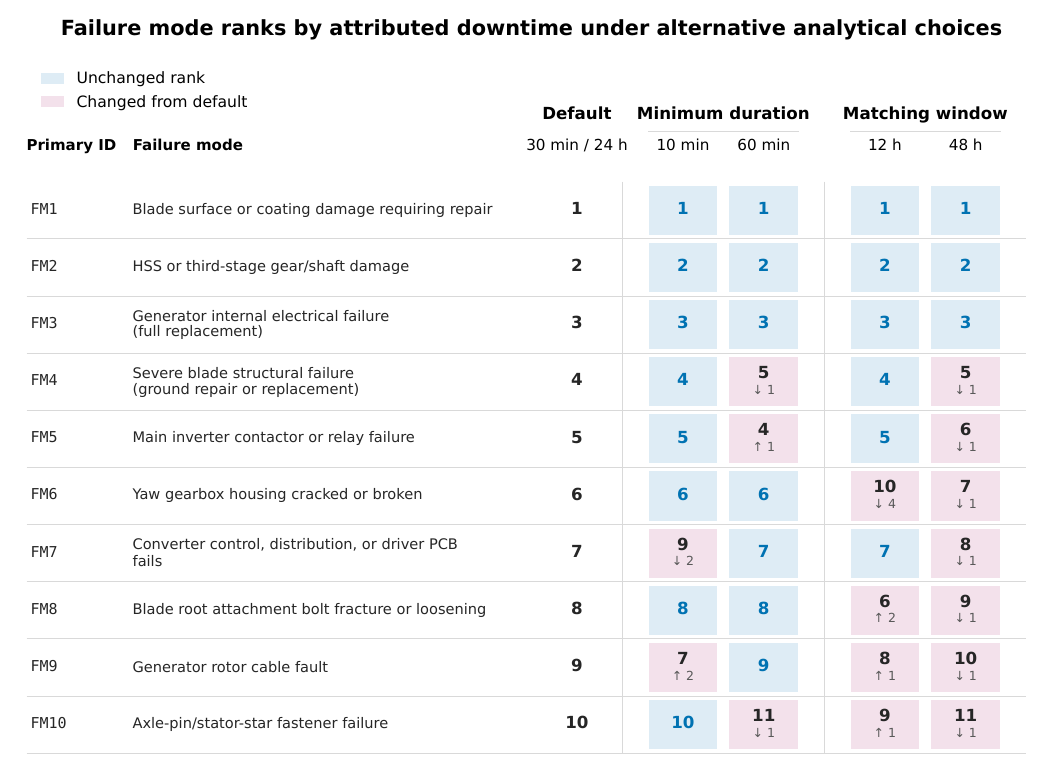}
    \caption[Parameter sensitivity of primary burden ranks]{Primary burden competition ranks for \texttt{FM1} to \texttt{FM10} across duration and matching scenarios (8,933-event retained cohort; header \emph{attributed downtime} denotes $B_f^{\mathrm{obs}}$, with four titles shortened). Blue cells mark unchanged ranks and pink cells mark shifts; non-default top-ten entrants are \texttt{FM11} (tenth at 60~min) and \texttt{FM25} (fourth at 48~h). \texttt{FM}: retained primary-burden failure-mode rank; HSS: high-speed shaft; PCB: printed circuit board.}
    \label{fig:rank_sensitivity}
\end{figure}

Across the retained cohort (Figure~\ref{fig:rank_sensitivity}), \texttt{FM1}, \texttt{FM2}, and \texttt{FM3} remain the top three under every scenario despite burden shifts (\texttt{FM1}: 0.6957 at 10~min to 0.8276 at 60~min). Lower ranks adjust. At 12~h, \texttt{FM6} drops to tenth and \texttt{FM8} rises to sixth. At both 60~min and 48~h, single-event \texttt{FM10} drops to eleventh as converter modes \texttt{FM11} (\emph{Capacitor bank contactor failed to open/close correctly}, tenth at 60~min) and \texttt{FM25} (\emph{Phase module power stage fails}, fourth at 48~h) enter, giving a 12-mode top-ten union across scenarios.

Replacing $E_f$ with full-fleet exposure preserves seven of the ten burden leaders (\texttt{FM1}, \texttt{FM2}, \texttt{FM4} to \texttt{FM8}). Narrow-cohort generator modes (\texttt{FM3}, \texttt{FM9}, \texttt{FM10}) exit the top ten once diluted across non-applicable turbines, so exposure scope and $J_f$ must accompany any conditional mode rank.

\subsection{Screening beyond positive burden: resolved-zero, unresolved, and flagged contexts}
\label{subsec:nonranked_evidence_screening}

Within the 8,933~retained events (2,597~attributed, 29.1\%; 5,376~resolved non-attributed, 60.2\%; 960~unresolved, 10.7\%), 426~contexts carry $N_f^{\mathrm{A}} = 0$ (363~resolved-zero and 63~wholly unresolved; 803~events in total). System-level attribution coverage $C_g^{\mathrm{A}}$ diverges from the zero-attribution mode share, defined as the fraction of evaluated retained modes in system $g$ with $N_f^{\mathrm{A}} = 0$. \emph{Drive Train} has $C_g^{\mathrm{A}} = 28.7\%$ alongside a 38.5\% zero-attribution mode share (42~modes spanning just 59~events). \emph{Pitch System} ($C_g^{\mathrm{A}} = 30.3\%$; 40.1\% mode share) and \emph{Yaw System} each add one alarm-only resolved-zero context with $N_f^{\mathrm{A}} > 0$ and $H_f^{\mathrm{A}} = 0$.

Table~\ref{tab:ch6_unranked_zero_attribution_modes} lists the five highest-count retained resolved-zero modes with $N_f^{\mathrm{A}} = 0$. These modes carry local non-ranked (\texttt{NR}) identifiers and are tie-broken deterministically by system, mode label, code, cohort, and applicability. \texttt{NR1} (CMS power loss; 46~events: 32~resolved, 14~unresolved) and safety-guard defects (\texttt{NR2}, \texttt{NR4}) show why non-stoppage monitoring and safety impairments need visibility outside downtime rankings. The contrast between \texttt{NR3} (11/11~resolved) and \texttt{NR5} (4/10~resolved) shows that resolved-zero status spans differing resolution shares.

\begin{table}[!htbp]
    \centering
    \footnotesize
    \setlength{\tabcolsep}{5pt}
    \renewcommand{\arraystretch}{1.12}
    \caption[Retained modes with no attributed events]{Five highest-count retained resolved-zero failure modes with no attributed events (local \texttt{NR} tags are display identifiers).}
    \label{tab:ch6_unranked_zero_attribution_modes}
    \begin{tabularx}{\linewidth}{@{} c l >{\RaggedRight\arraybackslash}X r r r @{}}
        \toprule
        \textbf{Mode} & \textbf{Turbine system} & \textbf{Failure mode} & $N_f^{\mathrm{M}}$ & $N_f^{\mathrm{R}}$ & $N_f^{\mathrm{U}}$ \\
        \midrule
        \texttt{NR1} & Condition Monitoring & CMS is de-energised by missing supply or tripped breaker & 46 & 32 & 14 \\
        \texttt{NR2} & Access and Safety & Door latch rubber protector missing & 18 & 15 & 3 \\
        \texttt{NR3} & Non-Pitch Hydraulics & Hydraulic leak at seal, O-ring, fitting, manometer, block face, or tank joint & 11 & 11 & 0 \\
        \texttt{NR4} & Access and Safety & Motor manual-drive port protective cover missing & 10 & 10 & 0 \\
        \texttt{NR5} & Nacelle & Nacelle closure latch damaged & 10 & 4 & 6 \\
        \bottomrule
    \end{tabularx}

    \vspace{2pt}
    \begin{minipage}{\linewidth}
        \footnotesize
        \textit{Note:} $N_f^{\mathrm{M}} = N_f^{\mathrm{R}} + N_f^{\mathrm{U}}$ ($N_f^{\mathrm{A}} = 0$). Two of four modes tied at ten events appear via deterministic tie-breaking. Manometer denotes a fluid pressure gauge; \texttt{NR}: non-ranked; CMS: condition monitoring system.
    \end{minipage}
\end{table}

The 213~quarantined flagged contexts span 1,514~events (354~attributed, 1,017~resolved non-attributed, 143~unresolved); together with the retained cohort, they reconcile to the fleet totals in Table~\ref{tab:ch5_fleet_reliability_summary}. When $B_f^{\mathrm{obs}}$ is compared against $B_{\mathrm{fleet},f}^{\mathrm{obs}}$ across the 117~positive-burden diagnostic contexts, the five leaders illustrate three quarantine rationales. First, \texttt{FLAG1} (\emph{Pitch System}: \emph{Pitch battery capacity loss or voltage collapse}; 65/19~eligible/attributed events in 130~turbines, 1,189.2~turbine-years; 0.2924 versus 0.1356) reflects mixed preventive-and-defect wording. Second, \texttt{FLAG2} (\emph{Rectifier-stage overcurrent fuse operation}; 2/1 in 7~turbines; 0.2807 versus 0.0070) and \texttt{FLAG3} (\emph{Thread protection fuse opens}; 85/20 in 206~turbines; 0.2776 versus 0.2042) capture protective fuse actuation without an isolated root fault, across contrasting cohort sizes. Third, \texttt{FLAG4} (\emph{Generator filter protection/component anomaly}; 1/1 in 7~turbines; 0.1585 versus 0.0040) and \texttt{FLAG5} (\emph{Pitch motor brake failed}; 20/10 in 130~turbines; 0.1193 versus 0.0553) represent unconfirmed component involvement. Separately, one electrical-pitch context (\emph{Low hydraulic oil level in pitch hydraulic unit}; 1/1~events, 4.667~SCADA hours, $B_{\mathrm{fleet},f}^{\mathrm{obs}} = 0.0018$) has its conditional scores withheld owing to topology contradiction.

\section{Discussion}
\label{sec:discussion}

\subsection{Engineering insights and positioning against wind-reliability and FMEA literature}
\label{subsec:engineering_literature}

Corroborating structured CMMS work orders against operational episodes reveals priorities that subsystem pooling and frequency rankings mask. Recurrent blade repair (\texttt{FM1}), rare prolonged mechanical and structural stoppages (\texttt{FM2}, \texttt{FM4}, \texttt{FM6}), and small-cohort generator faults (\texttt{FM3}, \texttt{FM9}, \texttt{FM10}) call for distinct maintenance, spare-parts, and OEM strategies. Neither rate rankings, which share only \texttt{FM1} and \texttt{FM8} with the burden ranking, nor fleet-wide subsystem totals capture this distinction alone.

\emph{Rotor Blades} leads annual attributed downtime in both the full and retained cohorts (1.512 and 1.4695~h per fleet turbine-year; Figure~\ref{fig:reliability_by_system_group} and Table~\ref{tab:ch6_system_group_context}). This contrasts with surveys in which pitch or hydraulics dominate: Carroll et al.~\cite{carroll_failure_2016} rank pitch and hydraulics first and blades fifth offshore, and Walgern et al.~\cite{walgern_reliability_2026} attribute 80.8\% (onshore) and 82.5\% (offshore) of rotor failures to pitch systems. In personal consultations and discussions, the operator providing the data drew on its familiarity with fleet-specific operational subtleties and technicians' day-to-day work to explain this pattern. Recurring blade work reflects minor repairs that extend service life where cost and procurement constrain whole-blade replacement on older models. A fleet-wide initiative for performance improvement of the blades also required downtime. Both accounts are consistent with the split between frequent surface and coating repairs (\texttt{FM1}) and rarer ground repairs or replacements (\texttt{FM4}). Blade leadership is therefore best read as recorded maintenance workload, not as evidence that blades fail more often than other systems. The same context underlies the blade-dominated event rates: five of the ten leading specific actions involve \emph{Rotor Blades} (Figure~\ref{fig:reliability_by_action}), including \emph{Repair vortex generators} (44~attributed events), although blade repair prompted by a visual inspection remains distinct from that performance-improvement initiative. Per-event consequence also separates the blade profiles. \texttt{FM1} averages 2.69~h per eligible event across 704~events, whereas \texttt{FM4} averages 19.16~h across 27 (Table~\ref{tab:ch6_primary_rpn_ranking}), so recurrent surface and coating work drives blade burden through frequency rather than outage length. Because the CMMS extract carries no initiative identifiers, the initiative's share of blade events and burden cannot be quantified.

Cross-study rate differences stem largely from event definitions and subsystem boundaries~\cite{hahn_recommended_2017}, because IEC~61400-26-1~\cite{iec_wind_availability_2019} standardises operating states rather than failure registers. The eligible rate ($\lambda^{\mathrm{M}} = 4.076$~events per turbine-year) is comparable to that of Walgern et al.~\cite{walgern_reliability_2026} (3.3~onshore and 4.3~offshore failures per turbine-year) and below that of Carroll et al.~\cite{carroll_failure_2016} (8.3~offshore). The event definitions differ. Carroll et al.~\cite{carroll_failure_2016} count unscheduled material-consuming visits, Walgern et al.~\cite{walgern_reliability_2026} require non-resettable component replacement (consolidating repeat visits per fault in their pitch study~\cite{walgern_reliability_2023}), and Wilkinson et al.~\cite{wilkinson_european_2010} require stoppages $\ge 1~\mathrm{h}$ with manual restart. This study, in contrast, retains all eligible work orders and their multiplicity.

Subsystem rankings also shift with metric choice, fleet technology, and taxonomy rules. \emph{Drive Train} rises from sixth by rate to second by retained burden (\texttt{SR2}), consistent with Pfaffel et al.~\cite{pfaffel_performance_2017}, who report drivetrains causing roughly one quarter of downtime despite low frequency. \emph{Control System}, in contrast, falls from fifth by rate to seventh by retained burden (\texttt{SR7}; 0.2439~h retained, 0.254~h all-eligible), as brief electronic resets keep its outage durations short. Technology and taxonomy shape rankings in other fleets too. Artigao et al.~\cite{artigao_failure_2021} report electrical dominance in DFIGs (40.08\% of failures) versus control dominance in SCIGs (55.09\%). Anderson et al.~\cite{anderson_trends_2025} group driver boards, capacitors, and busbars under converter phase modules, whereas Walgern et al.~\cite{walgern_reliability_2026} place main breakers and contactors in a separate generator-switching group.

In the FMEA literature, Scheu et al.~\cite{scheu_systematic_2019} catalogue analogous blade, gearbox, generator, and converter modes across 337~entries in one expert-led offshore hierarchy, compared with 1,047~system- and topology-partitioned retained contexts here. They nevertheless prioritise tower, substructure, transformer, and main-shaft monitoring, owing to offshore structural exposure and to safety, environmental, and intervention criteria beyond downtime. Tazi et al.~\cite{tazi_using_2017} rank gearboxes above blades when combining replacement and lost-output costs without structural failures. Closest in units is the downtime criticality of Ozturk et al.~\cite{ozturk_failure_2018} (h per turbine-year), which reports generator-led burdens of 21 and 48~h versus 15 and 6~h for blades across 500~kW temperate cohorts; their taxonomy pools converters in electrical systems and pitch in the hub. The lower magnitudes and blade-over-generator order here (1.4695 versus 0.3138) most plausibly reflect stricter attribution, finer taxonomy boundaries, and portfolio blade initiatives rather than superior reliability.

Fleet attributed downtime (6.294~h per turbine-year; 5.798 to 6.701~h across sensitivity scenarios) is likewise well below the 53 to 254~h per turbine-year (2.2 to 10.6~days) reported by the seven onshore surveys in Pfaffel et al.~\cite{pfaffel_performance_2017} that give both rate and downtime. The two measures differ in scope. Survey downtime in Pfaffel et al.~\cite{pfaffel_performance_2017} is stop-to-restart mean down time, including waiting, administrative, and logistics delays. Attributed downtime counts only explainable SCADA-observed non-generation hours linked to an eligible failure-related work order under the declared rules. It therefore excludes downtime whose cause cannot be identified from the available data and represents a traceable subset of fleet unavailability rather than an estimate of its total.

Within this scope, episode sharing explains only an approximately 2\% gap between event and episode means (5.467 versus 5.582~h). Upstream corpus limits and six accounting or operational factors drive the remainder, although their individual shares cannot be separated. Upstream, 3,441~\texttt{Not enough information} and 156~in-window \texttt{MISC}/\texttt{Other} WTG work orders, 1,307~contextual BoP work orders (including substation or feeder outages), and tasks outside the \emph{Corrective}/\emph{Predictive} extract lie outside the 10,447-event cohort. In addition, the CMMS work-order archive may itself contain recording gaps, so stoppages without a corresponding work order cannot be attributed. Downstream, external-cause precedence removes 4,880~\emph{Low wind} ($\ge 80\%$ below cut-in) and 313~grid or combined events, including opportunistic low-wind repairs~\cite{fox_review_2022,hadjoudj_review_2023,izquierdo_importance_2020}, while strict eligibility withholds 1,103~unresolved events. Episode duration is also bounded, because any generating interval splits an episode and at most one episode links to each work order despite multi-trip faults. Operationally, unverified planning admits campaign work, and minor onshore tasks match brief active repair benchmarks. Offshore studies report 9~h for minor blade repair versus 288~h for replacement~\cite{carroll_failure_2016} and 2.7~h technician presence per replacement visit~\cite{walgern_reliability_2026}, excluding logistics delays.

In consultations, the operator also noted that lost generation (MWh) is more actionable than hours, because revenue loss varies with wind speed, curtailment, and tariff. Attributed hours nonetheless provide a power-curve- and market-neutral baseline across heterogeneous models, on which counterfactual and cost analyses can later build.

\subsection{Methodological governance for operational FMEA}
\label{subsec:fmea_governance}

Fuzzy, multi-criteria, and dependency FMEA variants refine expert or OEM rating aggregation~\cite{huang_failure_2020,dinmohammadi_fuzzy-fmea_2013,kang_risk_2017,li_failure_2021,li_improved_2022,wang_integrated_2022}. Scoring physical burden $B_f^{\mathrm{obs}} = O_f^{\mathrm{M}} S_f^{\mathrm{obs}}$ instead removes ordinal distortion while keeping occurrence and per-event severity explicit. Empirical FMEAs treat missing detection data unevenly: Ozturk et al.~\cite{ozturk_failure_2018} imposed uniform visual-inspection detectability, Ervural and Ayaz~\cite{ervural_fully_2023} approximated detectability from inter-failure timing dispersion, and Tazi et al.~\cite{tazi_using_2017} omitted detectability for cost metrics. Given the archive boundaries in Subsection~\ref{subsec:exposure_burden}, omitting $D$ avoids mistaking \emph{Corrective}/\emph{Predictive} shares for measured precursor detection. The result is an auditable availability baseline that can be extended once monitoring and cost inputs are validated.

Multi-track governance keeps both unconfirmed outages and non-stoppage defects from becoming blind spots. Dual-stream \texttt{S3} support for 514 of 571~\emph{Insufficient evidence} cases shows that adding data streams cannot by itself resolve timestamp heaping, censoring, or state conflicts; explicit unresolved and provenance tracks remain necessary. Retaining resolved-zero modes surfaces recurring monitoring and safety impairments without downtime, including 46~CMS power-loss events (\texttt{NR1}) and missing safety guards (\texttt{NR2}, \texttt{NR4}). This aligns downtime-led FMEA with safety-aware monitoring frameworks~\cite{scheu_systematic_2019} while keeping wholly unresolved and alarm-only contexts distinct.

Quarantining the 213~flagged contexts similarly protects fleet priorities without dropping records. \emph{Replace fuse} ranks second in action downtime (Figure~\ref{fig:reliability_by_action}), but fuse-opening profiles (\texttt{FLAG2}, \texttt{FLAG3}) reflect protective trips rather than isolated root faults. Field diagnostics show an analogous symptom-to-cause gap when recurring rotor over-speed status trips stem from underlying gearbox bearing slipping rather than pitch-system faults~\cite{morshedizadeh_case_2023}. Quarantining symptomatic, mixed-wording, and unconfirmed profiles (\texttt{FLAG1} to \texttt{FLAG5}) trims ambiguous \emph{Converter} and \emph{Pitch System} burden and lifts \emph{Drive Train} from fourth to second (\texttt{SR2}). Pairing $B_f^{\mathrm{obs}}$ with $B_{\mathrm{fleet},f}^{\mathrm{obs}}$ further separates fleet-wide (\texttt{FLAG3}) from seven-turbine (\texttt{FLAG2}) fuse issues.

Within retained ranks, granularity and parent-system placement still require engineering review. Sparse counts (106 of 619~ranked modes rest on a single event) trade statistical stability for specificity. Converter modes (\texttt{FM5}, \texttt{FM7}) pool subcomponents, and blade profiles (\texttt{FM1}, \texttt{FM4}) embed repair route and legacy grades. \emph{Tower Structure} (\texttt{SR8}) reflects maintenance location rather than fault origin across oil contamination (\texttt{FM40}), corrosion (\texttt{FM55}), and \emph{Emergency-lantern unavailability} (\texttt{FM59}). In consultations, the operator questioned linking lantern work to turbine non-generation episodes, which shows that an accurate component label establishes neither valid episode linkage nor physical cause.

\subsection{Validity boundaries, uncertainty propagation, and architectural transferability}
\label{subsec:validity_transferability}

Stagewise uncertainties across curation, semantic labelling, attribution, and exposure propagate sequentially without a formal cross-stage variance decomposition. Five validity boundaries govern interpretation:

\begin{enumerate}[nosep]
    \item \textbf{Corpus scope and intervention status:} Counts are conditioned on the legacy \emph{Corrective}/\emph{Predictive} extract, with BoP contextual only. Absent planning, material, or travel tags allow attributed hours to blend fault outages, safe-work stops, campaigns, and logistics delays~\cite{carroll_failure_2016,walgern_reliability_2023}.

    \item \textbf{Semantic validity and multiplicity:} No blinded multi-expert adjudication has yet been performed. Single-author approval was lower on unresolved (46.7\%) and inapplicable (67.8\%) escapes than on specific titles (87.7\%)~\cite{malyi_wind_2026}, which implies potential false exclusions, and accepted misclassifications can shift stratum hours. Within one mode, multiplicity (as in the 101-order \emph{Replace gearbox} audit~\cite{malyi_wind_2026}) inflates $O_f^{\mathrm{M}}$ and lowers $S_f^{\mathrm{obs}}$ inversely without altering $B_f^{\mathrm{obs}}$. Across differing mode labels on one episode, however, multiplicity triggers \emph{Competing evidence} and reduces $B_f^{\mathrm{obs}}$, while compatible sharing couples strata.

    \item \textbf{Timing, archive horizons, and sensitivity:} Roughly 41\% hour heaping limits onset precision under temporal precedence, and the absence of pre-2021 alarm and status logs precludes uniform three-stream checks on 2017 to 2020 \emph{Low wind} episodes. Fleet downtime (5.798 to 6.701~h per turbine-year) and the top-three ranks hold across one-factor tests. Even so, 952 to 1,259~events shift outcome per scenario, and lower ranks reorder (\texttt{FM10} exits; \texttt{FM11} and \texttt{FM25} enter). Joint parameter interactions, sampling error, recurrent-event correlation, and farm clustering remain unmodelled~\cite{pelka_fielddatabased_2023}.

    \item \textbf{Exposure granularity:} Registered topology denominators include zero-event units, but they reflect hardware eligibility rather than component time at risk derived from installation and replacement logs. Small-cohort modes (such as seven-turbine \texttt{FM10}) therefore remain sensitive to single events.

    \item \textbf{Consequence and detectability scope:} Non-generation hours omit partial derating (capped below-rated output), wind-weighted energy loss, repair cost, safety or environmental effects, and unmeasured detectability.
\end{enumerate}

These limits separate numerical portability from architectural transferability. Reported rates, burdens, and ranks are specific to this 280-turbine fleet and cannot serve as universal benchmarks. The tool-agnostic pipeline, by contrast, can transfer to other wind and repairable fleets once recalibrated on local taxonomies and asset registers. Its stages (multi-source curation, provenance-linked structuring, mutually exclusive attribution, topology-eligible exposure, burden decomposition, and multi-track governance) can use alternative LLMs, rule-based cleaners, or classifiers~\cite{hodkiewicz_cleaning_2016,salo_work_2019,lutz_digitalization_2022}.

\subsection{Practical implications for operators and future research priorities}
\label{subsec:implications_future_work}

Provenance links across \texttt{WO\_ID} records, episodes, and applicable populations enable targeted operator and OEM action. Blade leaders (\texttt{FM1}, \texttt{FM4}, \texttt{FM8}) can be reconciled against inspection and campaign logs, and the 15~\texttt{FM2} drivetrain work orders audited against crane, spares, and exchange records. OEM reviews can focus on narrow-cohort generator modes (\texttt{FM3}, \texttt{FM9}, \texttt{FM10}). Quarantined profiles (\texttt{FLAG1} to \texttt{FLAG5}), non-stoppage monitoring and safety modes (\texttt{NR1}, \texttt{NR2}, \texttt{NR4}), and questioned links such as \emph{Emergency-lantern unavailability} call for adjudication. Reconciled profiles also support opportunity-window scheduling, predictive-maintenance case assembly without information leakage (excluding post-fault or post-repair inputs), and mature-fleet life-extension reviews~\cite{ziegler_lifetime_2018,pakenham_review_2021}.

At source level, international maintenance-data standards~\cite{iso_reliability_maintenance_data_2016,en_maintenance_terminology_2017} point to four CMMS upgrades: (i) separate fault-onset, execution, restoration, and closure timestamps plus a shutdown flag; (ii) explicit planned, recommended, campaign, and linked-order tags; (iii) enforced RDS-PP and reviewed failure-mode menus alongside free-text narratives; and (iv) asset registers linked to service and inspection records, supported by human-reviewed point-of-entry prompts.

Five research priorities follow from Subsection~\ref{subsec:validity_transferability}:

\begin{enumerate}[nosep]
    \item \textbf{Generation counterfactuals and O\&M costs:} Pair attributed episodes with wind- and curtailment-aware power-curve counterfactuals (MWh), tariffs, and labour, spares, and heavy-lift costs to quantify economic criticality without double-counting~\cite{tazi_using_2017,ozturk_failure_2018,li_failure_2021}.

    \item \textbf{Blinded multi-expert adjudication:} Adjudicate complete CMMS and inspection archives blind to automated labels~\cite{walgern_impact_2024,wang_human-llm_2024} and propagate label revisions into eligibility, attribution, and burden ranks~\cite{lutz_kpi_2023}.

    \item \textbf{Empirical detectability:} Fuse CMS vibration and oil histories, SCADA residuals, and alarm and status logs (from 2021) with adjudicated faults to quantify warning lead times, false alarms, and response effectiveness~\cite{scheu_systematic_2019,morshedizadeh_case_2023}.

    \item \textbf{Component time at risk and clustered uncertainty:} Incorporate component installation and replacement histories, check single-episode concentration on rare leaders (\texttt{FM2}, \texttt{FM4}, \texttt{FM6}), and model recurrent-event and farm-clustered uncertainty~\cite{pelka_fielddatabased_2023} (noting that probability-based occurrence would alter Equation~\eqref{eq:ch6_observed_burden}'s units and cancellation).

    \item \textbf{Hierarchical modes, dependencies, and cross-fleet validation:} Aggregate sparse profiles into reviewed hierarchies (recomputing de-duplication and exposure), model inter-mode dependencies~\cite{kang_risk_2017,wang_integrated_2022} and BoP outage allocation, and validate across independent onshore and offshore fleets.
\end{enumerate}

\section{Conclusions}
\label{sec:conclusions}

Integrating provenance-linked, semantically structured CMMS work orders with curated 10-minute SCADA telemetry, qualified alarm and status logs, and registered asset topologies across 280~onshore WTGs (31~farms; 2,563.3~commissioned turbine-years) yields five conclusions:

\begin{enumerate}[nosep]
    \item \textbf{Structured narratives enable failure-mode resolution:} Upstream LLM structuring and suitability review distilled 16,316~CMMS work orders into 10,447~eligible WTG events across 1,260~contexts (8,933~retained in 1,047~contexts; 1,514~flagged in 213~contexts), isolating pitch and component-level replacement work while preserving \texttt{WO\_ID} traceability.

    \item \textbf{Maintenance volume overstates attributed unavailability:} Of 10,447~events, 2,951 (28.2\%; $\lambda^{\mathrm{A}} = 1.151$ versus $\lambda^{\mathrm{M}} = 4.076$~events per turbine-year) link to primary attributed downtime across 2,890~unique episodes ($H_{\mathrm{ann}}^{\mathrm{A}} = 6.294$~h per turbine-year). Another 61.2\% resolve without attribution (chiefly \emph{Low wind}), and 10.6\% remain unresolved (58.3\% of these despite dual-stream \texttt{S3} coverage).

    \item \textbf{Burden decomposition separates archetypes with stable top leaders:} Across 619~positive-burden retained modes, $(O_f^{\mathrm{M}}, S_f^{\mathrm{obs}})$ decomposition separates recurrent blade-surface repair (\texttt{FM1}; 0.7401~h per applicable turbine-year), rare severe mechanical and structural stoppages (\texttt{FM2} at 0.3036, \texttt{FM4}, \texttt{FM6}), and small-cohort generator faults (\texttt{FM3} at 0.2442, \texttt{FM9}, \texttt{FM10}). Across duration and matching sensitivity tests, fleet downtime remains bounded (5.798 to 6.701~h per turbine-year) and \texttt{FM1} to \texttt{FM3} remain invariant.

    \item \textbf{Metric choice and exposure scope reshape priorities:} Rate and burden rankings share only two top-ten modes (\texttt{FM1}, \texttt{FM8}). Full-fleet exposure retains seven of the ten burden leaders, while \emph{Generator} ranks sixth fleet-wide (\texttt{SR6}); conditional mode and fleet system burdens must therefore be read jointly.

    \item \textbf{Multi-track governance avoids blind spots and unvalidated detectability:} Physical burden eliminates ordinal RPN distortion without imputing detectability ($D$). Quarantining 213~flagged contexts lifts \emph{Drive Train} from fourth to second in system burden (\texttt{SR2}), and unranked tracks keep non-stoppage monitoring and safety defects (\texttt{NR1}, \texttt{NR2}, \texttt{NR4}), unresolved contexts, and topology-contradicted cases inspectable.
\end{enumerate}

Although empirical magnitudes remain fleet-specific, this tool-agnostic architecture provides an auditable operational FMEA foundation across repairable fleets, supporting downstream extension to generation counterfactuals (MWh), O\&M costs, multi-expert adjudication, and empirical detectability.


\section*{Data Availability Statement}
\label{sec:data_availability}

\noindent The operational dataset analysed in this study, comprising multi-year SCADA telemetry, alarm and status logs, and CMMS work orders alongside asset-topology registers from a commercial multi-farm onshore wind fleet, is proprietary and commercially sensitive and therefore cannot be shared publicly. The upstream LLM semantic-structuring workflow that prepared the maintenance-record handover~\cite{malyi_wind_2026}, including its Python architecture, dynamic prompts, and data schemas, is publicly available under the MIT licence via Zenodo (\zenodolink{20707310}) and GitHub (\githublink{mvmalyi/llm-driven-wind-turbine-maintenance-log-labelling}). The Python analysis scripts developed for this study are not archived publicly owing to their tight coupling to proprietary operator data schemas and fleet-specific configuration tables. All methodological rules, equations, and aggregated results required to re-implement the framework on independent fleets are presented within this article.

\section*{Funding}

\noindent This study forms part of a PhD project on wind turbine reliability funded by the School of Engineering at the University of Edinburgh and received no external public, commercial, or not-for-profit grants. The funding source had no involvement in the study design; in the collection, analysis, and interpretation of data; in the writing of the manuscript; or in the decision to submit the article for publication.

\section*{Declaration of Competing Interest}

\noindent The operational data analysed in this study were provided by a commercial wind-farm operator. The operator's role was limited to data provision and operational consultations; it had no role in data preparation, study design, methodology, analysis, or interpretation of results. The operator reviewed the manuscript solely for commercial confidentiality before submission. The authors declare no other competing financial interests or personal relationships that could have appeared to influence the work reported in this paper.

\section*{Declaration of generative AI \\ and AI-assisted technologies in the manuscript preparation process}

\noindent During manuscript preparation, the authors used Google \texttt{gemini-4-neon} for linguistic and stylistic proofreading of the original draft and OpenAI \texttt{gpt-5.6-sol} to support optimisation and debugging of the Python analysis scripts. All artificial-intelligence-assisted text edits and code were reviewed, verified, and adjusted by the authors, who take full responsibility for the published article.

\section*{CRediT Authorship Contribution Statement}

\noindent \textbf{Max Malyi:} Conceptualisation, Data curation, Formal analysis, Investigation, Methodology, Software, Visualisation, Writing – original draft, Writing – review \& editing. \textbf{Jonathan Shek:} Resources, Supervision, Writing – review \& editing. \textbf{Alasdair McDonald:} Supervision, Writing – review \& editing. \textbf{André Biscaya:} Supervision, Writing – review \& editing.

\section*{Acknowledgements}

\noindent The authors thank EDINA, a centre for data and digital expertise at the University of Edinburgh, for providing direct OpenAI API access for the upstream LLM workflow, and the wind-farm operator for providing the operational data and for operational consultations.

\phantomsection
\addcontentsline{toc}{section}{References}
\bibliographystyle{references-style}
\bibliography{references}


\end{document}